\documentclass[twocolumn,floatfix,superscriptaddress,notitlepage,aps,prx]{revtex4-2}
\usepackage{graphicx}%
\usepackage{mathrsfs}
\usepackage{dcolumn}%
\usepackage{bm}%
\usepackage[colorlinks]{hyperref}
\hypersetup{citecolor=blue,linkcolor=blue,urlcolor=blue}
\usepackage{suffix}
\usepackage{xurl}
\usepackage{enumitem}
\usepackage{adjustbox} %
\usepackage{xr}
\usepackage{multirow}
\usepackage{xfrac}
\usepackage{amsmath}
\usepackage{amssymb}
\usepackage{braket}
\usepackage{physics}
\usepackage{amsthm}
\usepackage{natbib}
\usepackage{mathtools}
\usepackage{diagbox}
\usepackage[utf8]{inputenc}
\usepackage[english]{babel}
\usepackage{scalerel}[2014/03/10]
\usepackage{stackengine}
\usepackage{caption}
\usepackage{subcaption}
\usepackage{float}

\usepackage{ragged2e}
\usepackage{booktabs}

\newtheorem{assumption}{Assumption}[]

\newtheorem{theorem}{Theorem}[]

\newtheorem{lemma}[]{Lemma}

\theoremstyle{definition}

\makeatletter
\@addtoreset{proofpart}{theorem}
\@addtoreset{proofcase}{theorem}
\makeatother
\renewcommand{\exp}[1]{e^{ #1 }}

\usepackage{ulem}

\newcommand{\thu}{Department of Mathematical Sciences, Tsinghua University,  Beijing 100084, China}
\newcommand{\YMSC}{Yau Mathematical Sciences Center, Tsinghua University,  Beijing 100084, China}
\newcommand{\bimsa}{Yanqi Lake Beijing Institute of Mathematical Sciences and Applications, Beijing 100407, China }

\newcommand{\IIIS}{Institute for Interdisciplinary Information Sciences, Tsinghua University, Beijing 100084, China}

\newcommand{\Tencent}{Tencent Quantum Laboratory, Tencent, Shenzhen, Guangdong 518057, China}
\newcommand{\thuPhysics}{State Key Laboratory of Low Dimensional Quantum Physics, Department of Physics, Tsinghua University, 100084, Beijing, China}
\newcommand{\FSCQI}{Frontier Science Center for Quantum Information, 100184, Beijing, China}
\newcommand{\affCFCS}{Center on Frontiers of Computing Studies, Peking University, Beijing 100871, China}
\newcommand{\affPKUCS}{School of Computer Science, Peking University, Beijing 100871, China}

\RenewDocumentCommand{\tr}{m}{\operatorname{Tr} \left( #1 \right)}
\RenewDocumentCommand{\Tr}{m}{\operatorname{Tr} \left( #1 \right)}

\begin{document}

\title{{Learning} Target-Equivalent Noise Channels with Applications in Hamiltonian Simulation}

\author{Ruiqi Zhang}
\thanks{These authors contributed equally to this work.}
\affiliation{\YMSC}
\affiliation{\thu}

\author{Zhiwen Zong}
\thanks{These authors contributed equally to this work.}
\affiliation{\Tencent}

\author{Yi-Cong Zheng}
\noaffiliation

\author{Rui-Cheng Guo}
\affiliation{\thuPhysics}
\affiliation{\FSCQI}

\author{Zhenxing Zhang}
\noaffiliation

\author{Yulei Ye}
\noaffiliation

\author{Weixiao Sun}
\affiliation{\Tencent}
\affiliation{\IIIS}

\author{Sainan Huai}
\affiliation{\Tencent}

\author{Shuo Zhou}
\affiliation{\Tencent}
\affiliation{\affCFCS}
\affiliation{\affPKUCS}

\author{Shengyu Zhang}
\thanks{shengyzhang@tencent.com}
\affiliation{\Tencent}

\author{Zhaohui Wei}
\thanks{weizhaohui@gmail.com}
\affiliation{\YMSC}
\affiliation{\bimsa}

\begin{abstract}
Many quantum error mitigation (QEM) protocols rely on detailed knowledge of the underlying noise, but obtaining such information through complete noise-channel reconstruction can be costly. We introduce \textit{target-equivalent noise learning} (TENL), a QEM framework that learns a sparse Pauli--Lindblad (SPL) model from noisy Pauli expectation values obtained from structure-matched Clifford circuits. This target-equivalent model reproduces the noisy expectation values of a target circuit without necessarily reconstructing the full and more complicated physical noise model.
Under an angle-independent SPL noise assumption, we prove that exact agreement on the complete structure-matched Clifford circuit family extends to arbitrary rotation angles, including those yielding non-Clifford circuits.
We further establish that target-equivalent models support common QEM protocols, including zero-noise extrapolation (ZNE) and probabilistic error cancellation (PEC) and perform well on actual noisy quantum circuits.
Using nine connected qubits of a 13-qubit superconducting quantum processor, we experimentally demonstrate that TENL-assisted ZNE substantially reduces computational errors in finite-step Ising dynamics, while subsequent Trotter-error extrapolation further improves agreement with the continuous-time reference. For a ten-step circuit containing up to 180 native controlled-$Z$ gates, TENL-assisted mitigation gives a zero-noise point estimate within $10^{-2}$ of the noiseless finite-$N$ reference. Finite-shot numerical simulations on circuits with up to 64 qubits provide further evidence of the effectiveness of TENL at larger circuit sizes.

\end{abstract}

\maketitle

\section{Introduction}
\label{sec:intro}

Quantum error mitigation (QEM) improves the accuracy of expectation values
estimated on noisy quantum processors by combining measurements from noisy
circuits with classical post-processing, without the additional qubits
required by quantum error
correction~\cite{temmeErrorMitigationShortDepth2017,liEfficientVariationalQuantum2017,endoPracticalQuantumError2018,kandalaErrorMitigationExtends2019,qinOverviewQuantumError2022,caiQuantumErrorMitigation2023}.
Many QEM protocols rely on a model of the circuit noise and are therefore
limited by the accuracy of this
model~\cite{goviaBoundingSystematicError2025}.
For example, probabilistic error cancellation (PEC) implements the inverse of
the modeled noise as a quasiprobability mixture of noisy circuits with inserted
Pauli
gates~\cite{temmeErrorMitigationShortDepth2017,endoPracticalQuantumError2018,takagiOptimalResourceCost2021,jiangPhysicalImplementabilityLinear2021,piveteauQuasiprobabilityDecompositionsReduced2022,vandenbergProbabilisticErrorCancellation2023,koyluogluMeasuringCentralCharge2026}.
Tensor-network error mitigation (TEM) instead applies a tensor-network
representation of this inverse to the measurement data in classical
post-processing~\cite{filippovScalableTensornetworkError2023,filippovScalabilityQuantumError2024,manginiTensorNetworkNoise2024},
and has been demonstrated on $91$
qubits~\cite{fischerDynamicalSimulationsManybody2026}.
Zero-noise extrapolation (ZNE) measures expectation values at several
amplified noise strengths and extrapolates them to the zero-noise
limit~\cite{temmeErrorMitigationShortDepth2017,liEfficientVariationalQuantum2017,dumitrescuCloudQuantumComputing2018,kandalaErrorMitigationExtends2019,giurgica-tironDigitalZeroNoise2020,heZeronoiseExtrapolationQuantumgate2020a,mohammadipourDirectAnalysisZNE2025};
in a $127$-qubit experiment, the noise is amplified by inserting Pauli
operations sampled from a characterized noise
model~\cite{kimEvidenceUtilityQuantum2023}.

A standard way to characterize the noise without structural assumptions is
quantum process tomography, but its experimental and data-processing
costs grow exponentially with the number of
qubits~\cite{mohseniQuantumProcessTomography2008}.
A common way to reduce this cost is to impose structure on the noise.
\textit{Pauli twirling} exploits the fact that Clifford operations map Pauli operators to Pauli operators under conjugation. Random Pauli gates are inserted before each Clifford layer, with compensating Pauli gates after it to preserve the ideal operation. Averaging over these randomized circuits yields a Pauli noise channel~\cite{bennettPurificationNoisyEntanglement1996,Kern_2005,gellerEfficientErrorModels2013,wallmanNoiseTailoringScalable2016}.
The resulting Pauli channel, however, still has $4^n-1$ parameters for $n$ qubits.
To obtain a tractable model, one can approximate the noise by a composition of elementary Pauli channels, each applying a fixed low-weight Pauli operator with some probability. Here, \textit{weight} is the number of qubits on which the operator acts nontrivially; the chosen qubit tuples follow the device’s crosstalk connectivity, including adjacent qubits, shared readout lines, and long-range parasitic couplings, etc.~\cite{harperEfficientLearningQuantum2020,harperFastEstimationSparse2021,harperLearningCorrelatedNoise2023}. %

This approximation, known as the \textit{sparse Pauli--Lindblad} (SPL) noise model, neglects high-weight correlated errors. In return, for a fixed maximum weight, the number of parameters per layer of the SPL model grows only polynomially with $n$.

In practice, the SPL model is learned layer by layer on large processors, with
the noise attributed mainly to layers of parallel two-qubit
gates~\cite{vandenbergProbabilisticErrorCancellation2023,van_den_Berg_2024}.
The target circuit is decomposed into such layers interleaved with single-qubit gates. An SPL model is learned for each distinct two-qubit
gate layer and reused at every occurrence of the same layer~\cite{vandenbergProbabilisticErrorCancellation2023,kimEvidenceUtilityQuantum2023}. This layerwise characterization approach has enabled
PEC~\cite{vandenbergProbabilisticErrorCancellation2023},
ZNE~\cite{kimEvidenceUtilityQuantum2023}, and
TEM~\cite{fischerDynamicalSimulationsManybody2026} experiments on large
processors.%

For many quantum algorithms, such as variational quantum algorithms and Hamiltonian simulation, the quantities of interest are expectation values of a specified observable
for a fixed input state and circuit family~\cite{kandalaHardwareefficientVariationalQuantum2017,lloydUniversalQuantumSimulators1996,kandalaErrorMitigationExtends2019,kimEvidenceUtilityQuantum2023,fischerDynamicalSimulationsManybody2026}.
QEM for such algorithms therefore needs to recover only these expectation values,
not the full action of the noise
channels~\cite{czarnikErrorMitigationClifford2021}. Crucially, different noise models
can produce identical noisy expectation values~\cite{chenLearnabilityPauliNoise2023,chenDisambiguatingPauliNoise2026,tran2023localityerrormitigationquantum}.
This motivates a task-specific approach to noise learning: can a simpler SPL
model reproduce the target noisy expectation values and reduce the cost of
standard QEM protocols? Such an approach should also allow the noise to differ
across occurrences of the same layer~\cite{PhysRevX.9.021045,veitiaTestingContextindependenceQuantum2020,Sarovar2020detectingcrosstalk,PRXQuantum.2.040338} and can be directly incorporated into standard QEM protocols to substantially reduce the overall computational costs.

We introduce the \textit{target-equivalent noise
learning} (TENL) framework for QEM.
TENL learns an SPL noise model from noisy expectation values obtained on Clifford training circuits, on which the ideal expectation values can be computed efficiently on a classical computer~\cite{czarnikErrorMitigationClifford2021,strikisLearningBasedQuantumError2021,zhangCliffordPerturbationApproximation2024,fontanaClassicalSimulationsNoisy2025,rudolphPauliPropagationComputational2025}.
To construct the training circuits, we replace the rotation angles in the target
circuit with multiples of $\pi/2$, while keeping its structure unchanged.
For a fixed input state, we call a noise model \textit{target-equivalent} to the physical noise model if both models give the same noisy expectation value for every Pauli term in the target observable on every such Clifford circuit.
Under an angle-independent SPL noise assumption, we prove that this equality
extends to arbitrary rotation angles, including those yielding non-Clifford
circuits with the same structure. We stress that a target-equivalent SPL noise model can be much simpler than the physical
noise model, because noise components that do not affect the target expectation
values need not be represented.
Moreover, unlike layerwise model reuse, TENL assigns a separate noise channel
to every occurrence of a layer, allowing repeated layers to have different noise.

We show that the learned target-equivalent model can be incorporated into
standard QEM protocols, including ZNE and PEC.
In \textit{TENL-assisted ZNE}, we amplify the noise by inserting Pauli
operations sampled from the learned target-equivalent noise model rather than
from the physical noise model. In \textit{TENL-assisted PEC}, we use the inverse of the learned
model in place of that of the physical noise model.
Under exact target equivalence and the stated SPL assumptions, we establish
target-equivalent noise amplification and recovery by inversion.
In particular, we show that TENL-assisted PEC gives an unbiased estimation.
Moreover, since the learned model need not contain noise components that do not affect the target expectation values, TENL-assisted PEC can have a substantially lower sampling overhead than PEC based on the physical noise model.

Beyond ZNE and PEC, the learned SPL model can support
learning-based QEM protocols, including
variable-noise Clifford data regression
(vnCDR)~\cite{czarnikErrorMitigationClifford2021,loweUnifiedApproachDatadriven2021}
and learning-based PEC
(LBPEC)~\cite{strikisLearningBasedQuantumError2021}, yielding similar advantages over their counterparts based on the physical noise model. %

We experimentally demonstrate TENL-assisted ZNE by simulating the dynamics of
a two-dimensional transverse-field Ising model using a second-order Trotter
decomposition~\cite{childsTheoryTrotterError2021} on nine connected qubits of
a 13-qubit superconducting quantum
processor~\cite{buTantalumAirbridgesScalable2025}.
TENL-assisted ZNE reduces deviations from the corresponding noiseless
expectation values by more than an order of magnitude for circuits with two
to five Trotter steps and also effectively mitigates noise in a deeper
ten-step circuit containing up to 180 native controlled-$Z$ gates.
By further extrapolating the two- to five-step zero-noise estimates to zero
step size, we successfully mitigate the algorithmic error introduced by the Trotter
decomposition~\cite{endoMitigatingAlgorithmicErrors2019,rendonImprovedAccuracyTrotter2024,watsonExponentiallyReducedCircuit2025,mohammadipourDirectAnalysisZNE2025}.

To assess performance at larger circuit sizes, we numerically evaluate TENL
on circuits with up to $64$ qubits.
We simulate the same type of Trotterized Ising circuit on two-dimensional square lattices, in
which the physical noise is described by an SPL model at noise levels
comparable to those of current superconducting quantum processors. We also account for finite-shot statistical errors. Across a range of noise levels, the learned models predict the
noisy local magnetization with absolute errors predominantly between $10^{-4}$ and
$10^{-2}$, demonstrating the effectiveness of TENL for large-scale quantum circuits.

\section{Results}
\label{sec:results}

\subsection{Target-equivalent noise learning (TENL)}
\label{sec:results_learning_equivalent}

We consider an $n$-qubit parameterized circuit
\begin{equation}
  C(\bm{\theta})=U_L(\theta_L)\cdots U_1(\theta_1),
  \qquad
  U_l(\theta_l)=e^{-i\theta_lP_l/2}C_l ,
  \label{eq:results_general_pqc}
\end{equation}
where $\bm{\theta}=(\theta_1,\ldots,\theta_L)$ is the vector of rotation angles, $L$ is
the number of layers, $P_l\in\{I,X,Y,Z\}^{\otimes n}$ is a Pauli operator, and
$C_l$ is a Clifford operation.
We denote the associated layer and circuit channels by
$\mathcal{U}_l(\theta_l)$ and $\mathcal{C}(\bm{\theta})$, respectively.
For a fixed, known stabilizer input state $\rho_{\rm in}$, the target
observable is
\begin{equation}
  O=\sum_{P\in\mathcal{S}_O}\alpha_P P,
  \qquad |\mathcal{S}_O|=\mathrm{poly}(n),
  \label{eq:target_observable}
\end{equation}
where $\mathcal{S}_O$ contains Pauli operators and $\alpha_P\in\mathbb{R}$.
The ideal target expectation value is
$\langle O(\bm{\theta})\rangle
=\tr{O\,\mathcal{C}(\bm{\theta})(\rho_{\rm in})}$.

As a running example, we consider the transverse-field Ising model used in
our experiments and numerical simulations, with Hamiltonian
\begin{equation}
  H=-J\sum_{\langle i,j\rangle\in E}Z_iZ_j
  +h\sum_iX_i,
  \label{eq:ising_hamiltonian}
\end{equation}
where $E$ specifies the interacting qubit pairs, $J>0$ is the uniform Ising
coupling, and $h$ is the uniform transverse
field~\cite{feynmanSimulatingPhysicsComputers1982,lloydUniversalQuantumSimulators1996,sachdevQuantumPhaseTransitions2011,zhangObservationManyBody2017,kimEvidenceUtilityQuantum2023,vandenbergProbabilisticErrorCancellation2023}.
We approximate the exact time evolution $e^{-iHT}$ using $N$ second-order
symmetric Trotter steps~\cite{suzukiGeneralTheoryFractal1991,hatanoFindingExponentialProduct2005,childsTheoryTrotterError2021}.
Each Trotter step consists of $ZZ$ rotations between two sets of parallel $X$
rotations at half the single-step $X$-rotation angle, yielding
\begin{equation}
  \begin{aligned}
  \ket{\psi_N(T)}
  ={}&\Biggl[
  \prod_i R_{X_i}\!\left(\frac{\delta\theta_h}{2}\right)
  \prod_{\langle i,j\rangle\in E}
  R_{Z_iZ_j}\!\left(\delta\theta_J\right) \\
  &\qquad\times
  \prod_i R_{X_i}\!\left(\frac{\delta\theta_h}{2}\right)
  \Biggr]^N\ket{0}^{\otimes n}.
  \end{aligned}
  \label{eq:ising_trotter_step}
\end{equation}
Here $R_P(\varphi)=e^{-i\varphi P/2}$, $\theta_h=2hT$ and $\theta_J=-2JT$
are the total rotation angles, and $\delta\theta_h=\theta_h/N$ and
$\delta\theta_J=\theta_J/N$ are the single-step angles.

\begin{figure*}[t!]
  \centering
  \includegraphics[width=0.98\textwidth]{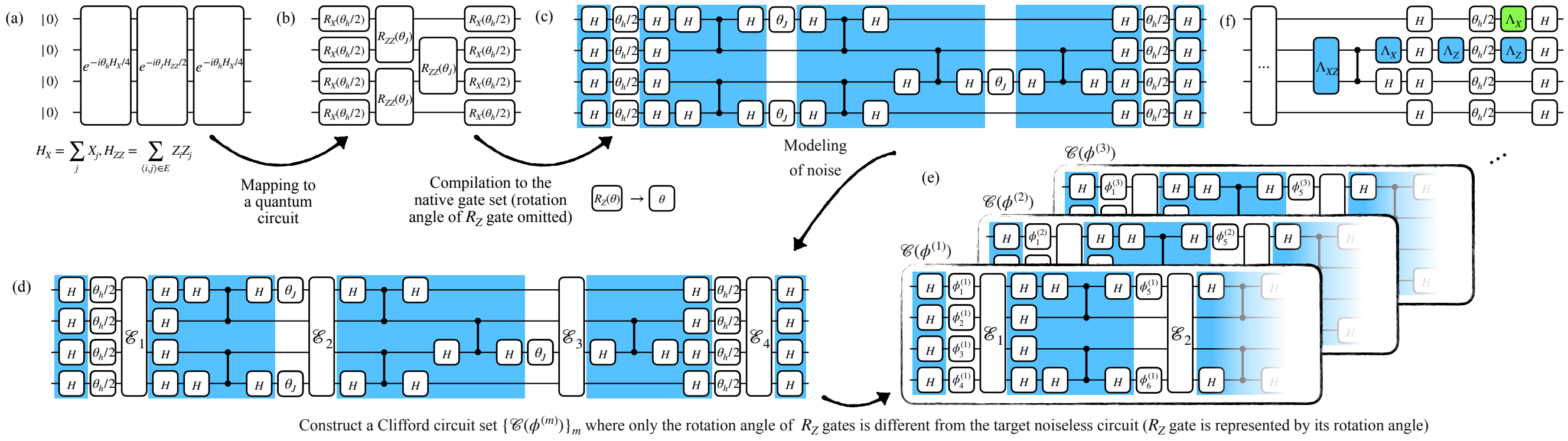}
  \caption{
  \justifying
  Workflow of target-equivalent noise learning (TENL), illustrated for one
  second-order symmetric Trotter step ($N=1$) of the transverse-field Ising
  evolution. For $N=1$, the single-step angles equal the total angles, so
  panels (a)--(e) label them simply as $\theta_h$ and $\theta_J$.
  (a) Operator-level representation of the Trotter step.
  (b) Decomposition into parallel $R_X$ rotations and $R_{ZZ}$ rotations on the
  edges of the interaction graph. (c) Compilation into Hadamard, $R_Z$, and
  controlled-$Z$ gates, which separates the parameterized $R_Z$ rotations from
  the fixed Clifford blocks; a box containing only an angle denotes an $R_Z$
  rotation.
  (d) Effective noise channels placed after the compiled ideal layers. Virtual
  $R_Z$ rotations are not assigned separate noise channels; angle-independent
  residual effects are absorbed into the adjacent channels. (e) Clifford
  training circuits, obtained by replacing the $R_Z$ angles with Clifford angles
  while preserving the compiled circuit structure and the noise locations. (f) Examples of
  noise components that either leave the target Pauli expectation values unchanged or have indistinguishable effects on them. Here $\Lambda_P$ denotes a Pauli-$P$ noise
  channel. For a target observable $O_Z=\sum_{P\in\mathcal{S}_Z}\alpha_P P$
  with $\mathcal{S}_Z\subseteq\{I,Z\}^{\otimes n}$, the green $\Lambda_X$
  channel does not affect any target Pauli expectation value: propagation
  through the final Hadamard gate maps it to a $\Lambda_Z$ channel at the
  output, which leaves every $P\in\mathcal{S}_Z$ invariant. For the channels
  shown in blue, the target Pauli expectation values depend only on the sum of
  their rates, so the individual rates cannot be identified.}
  \label{fig:lcqem_workflow}
\end{figure*}

Figure~\ref{fig:lcqem_workflow}(a)--(c) shows the compilation into Hadamard,
$R_Z$, and controlled-$Z$ gates.
All angle dependence is contained in the $R_Z$ gates, while the remaining gates
form fixed Clifford blocks, yielding the parameterized structure in
Eq.~\eqref{eq:results_general_pqc}.

We place an effective noise channel $\mathcal{E}_l$ after each ideal layer
$\mathcal{U}_l(\theta_l)$, giving the noisy
circuit channel
\begin{equation}
  \widetilde{\mathcal{C}}(\bm{\theta})
  =\mathcal{E}_L\circ\mathcal{U}_L(\theta_L)
  \circ\cdots\circ
  \mathcal{E}_1\circ\mathcal{U}_1(\theta_1),
  \label{eq:results_general_noisy_pqc}
\end{equation}
where $\circ$ denotes channel composition.
The corresponding noisy target expectation value is
$\langle O_{\rm noisy}(\bm{\theta})\rangle
=\tr{O\,\widetilde{\mathcal{C}}(\bm{\theta})(\rho_{\rm in})}$.
For the compiled circuit shown in Fig.~\ref{fig:lcqem_workflow}(d),
we group adjacent Clifford gates into layers.
The individual noise channels within each layer are combined into a single
noise channel.

We assign a separate noise channel to each layer and assume that these channels
are independent of the rotation
angles~\cite{PhysRevA.96.022330,krantzQuantumEngineersGuide2019}.
Each $\mathcal{E}_l$ is modeled as an SPL channel, expressed as a composition of
elementary Pauli channels,
\begin{equation}
  \begin{aligned}
    \mathcal{E}_{l,k}(\rho)
    &=\omega_{l,k}\rho+
    (1-\omega_{l,k})P_{l,k}\rho P_{l,k},\\
    \mathcal{E}_l
    &=\bigcirc_{k\in\mathcal{K}_l}\mathcal{E}_{l,k},
  \end{aligned}
  \label{eq:spl_noise_model}
\end{equation}
where $\mathcal{K}_l$ indexes the preselected Pauli generators $P_{l,k}$
for layer $l$, each acting nontrivially on at most a constant number of qubits.
These elementary Pauli channels commute and are parameterized by nonnegative
Pauli--Lindblad noise rates $\lambda_{l,k}$, with
$\omega_{l,k}=(1+e^{-2\lambda_{l,k}})/2$.
The circuit has $M_{\rm noise}:=\sum_{l=1}^{L}|\mathcal{K}_l|
=\mathrm{poly}(n,L)$ unknown rates.
We refer to $\{\mathcal{E}_l\}_{l=1}^{L}$ as the \textit{physical noise model}.

In TENL, we learn a model of the form of Eq.~\eqref{eq:spl_noise_model} from
Clifford training circuits, which are obtained by replacing every rotation angle with a Clifford angle while keeping the
compiled circuit and the noise channels $\{\mathcal{E}_l\}$ unchanged,
as illustrated in Fig.~\ref{fig:lcqem_workflow}(e).
We replace the rotation-angle vector $\bm{\theta}$ with sampled Clifford-angle vectors
$\bm{\phi}^{(m)}\in\{0,\pi/2,\pi,3\pi/2\}^{L}$ (Sec.~\ref{sec:learning_spl_parameters}).
Each resulting circuit is paired with a Pauli term $P_m\in\mathcal{S}_O$; we call
$(\mathcal{C}(\bm{\phi}^{(m)}),P_m)$ a \textit{circuit--Pauli pair}.
The ideal expectation value
\begin{equation}
  s_m:=\tr{P_m\,\mathcal{C}(\bm{\phi}^{(m)})(\rho_{\rm in})}
  \in\{0,\pm1\}
  \label{eq:results_ideal_training_response}
\end{equation}
is efficiently computable
classically~\cite{gottesmanHeisenbergRepresentationQuantum1998,aaronsonImprovedSimulationStabilizer2004b}.
We retain only pairs with $s_m\neq0$.

For each retained pair, propagating $P_m$ backward through the Clifford circuit
gives a single Pauli operator $Q_l^{(m)}$ at each noise channel $\mathcal{E}_l$;
together, these operators form the Pauli path of the pair.
An elementary Pauli channel multiplies the expectation value by
$e^{-2\lambda_{l,k}}$ if its generator $P_{l,k}$ anticommutes with
$Q_l^{(m)}$, and leaves it unchanged otherwise.
Setting $M_{m,(l,k)}=1$ in the first case and $M_{m,(l,k)}=0$ in the second,
we obtain the noisy expectation value of the pair,
\begin{equation}
  \begin{aligned}
    f_m&:=\tr{P_m\,\widetilde{\mathcal{C}}(\bm{\phi}^{(m)})
    (\rho_{\rm in})}\\
    &=s_m\exp{-2\sum_{l,k}M_{m,(l,k)}\lambda_{l,k}}.
  \end{aligned}
  \label{eq:results_noisy_training_response}
\end{equation}
Collecting the noisy expectation values of the $M_{\rm row}$ retained pairs
into $\bm f=(f_1,\ldots,f_{M_{\rm row}})^{\mathsf T}$ and the noise rates into
$\bm\lambda\in\mathbb{R}^{M_{\rm noise}}$ gives the linear system
\begin{equation}
  M\bm{\lambda}
  =-\frac{1}{2}\log|\bm f|,
  \label{eq:lcqem_linear_system}
\end{equation}
where the logarithm and the absolute value act componentwise.
The binary learning matrix $M$ and the signs $s_m$ are computed classically;
only the noisy expectation values $f_m$ are estimated on the quantum processor,
from a finite number of measurement shots.
Let $\widehat f_m$ denote these estimates.
Assuming they are all nonzero, we fit the noise rates using nonnegative least
squares (NNLS)~\cite{lawsonSolvingLeastSquares1995},
\begin{equation}
  \hat{\bm{\lambda}}
  =\arg\min_{\bm{\lambda}\geq0}
  \left\|M\bm{\lambda}
  +\frac{1}{2}\log|\widehat{\bm f}|\right\|_2^2 .
  \label{eq:lcqem_nnls}
\end{equation}
The fitted rates $\hat{\lambda}_{l,k}$ define the \textit{learned model}
$\{\mathcal{E}_l'\}_{l=1}^{L}$, whose channels have the SPL form in
Eq.~\eqref{eq:spl_noise_model} with $\omega_{l,k}$ replaced by
$\omega_{l,k}'=(1+e^{-2\hat{\lambda}_{l,k}})/2$.

\subsection{Target equivalence suffices for QEM}
\label{sec:results_equivalent_channel_guarantees}

We now formalize the notion of a target-equivalent model and establish
theoretical guarantees for TENL-assisted PEC and ZNE.
We call the set of all circuit--Pauli pairs $(\mathcal{C}(\bm{\phi}),P)$ with
$\bm{\phi}\in\{0,\pi/2,\pi,3\pi/2\}^{L}$ and $P\in\mathcal{S}_O$ the
\textit{Clifford-angle family}, where $\mathcal{S}_O$ is defined in
Eq.~\eqref{eq:target_observable}.
The learned model $\{\mathcal{E}_l'\}_{l=1}^{L}$ is target-equivalent to the
physical noise model $\{\mathcal{E}_l\}_{l=1}^{L}$ if, for every pair in the
Clifford-angle family,
\begin{equation}
\begin{aligned}
  &\tr{
  P\,
  \mathcal{E}_L\circ\mathcal{U}_L(\phi_L)
  \circ\cdots\circ
  \mathcal{E}_1\circ\mathcal{U}_1(\phi_1)
  (\rho_{\rm in})
  } \\
  =\;&
  \tr{
  P\,
  \mathcal{E}_L'\circ\mathcal{U}_L(\phi_L)
  \circ\cdots\circ
  \mathcal{E}_1'\circ\mathcal{U}_1(\phi_1)
  (\rho_{\rm in})
  } .
\end{aligned}
\label{eq:equivalent_noise_condition}
\end{equation}
We refer to this condition as \textit{target equivalence}.
It requires the two models to give equal noisy target expectation values, but
does not require equal noise rates or identical channels.

To describe noise amplification, we introduce a noise gain factor $G\geq0$
and define the corresponding channels $\mathcal{E}_l^{(G)}$ and
$\mathcal{E}_l^{\prime(G)}$ by $\lambda_{l,k}\mapsto G\lambda_{l,k}$ and
$\hat{\lambda}_{l,k}\mapsto G\hat{\lambda}_{l,k}$, respectively.
Here, $G=0$ corresponds to the noiseless case, while $G=1$ corresponds to
the original noise level.

\begin{theorem}[Theoretical guarantees for TENL-assisted QEM]
\label{thm:target_equivalence_consequences}
Consider the parameterized circuits in Eq.~\eqref{eq:results_general_pqc},
with a fixed input state $\rho_{\rm in}$ and Pauli support $\mathcal{S}_O$.
Assume that the noise models $\{\mathcal{E}_l\}_{l=1}^{L}$ and
$\{\mathcal{E}_l'\}_{l=1}^{L}$ are independent of the rotation angles and
satisfy Eq.~\eqref{eq:equivalent_noise_condition}.
The following statements hold for all $\bm{\theta}\in[0,2\pi)^L$ and
all observables $O=\sum_{P\in\mathcal{S}_O}\alpha_P P$ with real
coefficients $\alpha_P$.

\medskip
\noindent\textup{(i) Arbitrary rotation angles.}
Let $\widetilde{\mathcal{C}}'(\bm{\theta})$ denote the noisy circuit
channel obtained by replacing each $\mathcal{E}_l$ with
$\mathcal{E}_l'$. Then
\begin{equation}
  \tr{
    O\,\widetilde{\mathcal{C}}(\bm{\theta})(\rho_{\rm in})
  }
  =
  \tr{
    O\,\widetilde{\mathcal{C}}'(\bm{\theta})(\rho_{\rm in})
  }.
  \label{eq:equivalent_noise_all_angles_observable}
\end{equation}

\medskip
\noindent\textup{(ii) Noise amplification.}
If both noise models have the SPL form in
Eq.~\eqref{eq:spl_noise_model}, then, for every noise gain factor
$G\geq1$,
\begingroup\small
\begin{equation}
\begin{aligned}
&\operatorname{Tr}\!\Bigl[
O\,\mathcal{E}_L^{\prime(G-1)}\circ\mathcal{E}_L\circ
\mathcal{U}_L(\theta_L)\\
&\qquad\circ\cdots\circ
\mathcal{E}_1^{\prime(G-1)}\circ\mathcal{E}_1\circ
\mathcal{U}_1(\theta_1)(\rho_{\rm in})\Bigr]\\
={}&\operatorname{Tr}\!\Bigl[
O\,\mathcal{E}_L^{\prime(G)}\circ\mathcal{U}_L(\theta_L)
\circ\cdots\circ
\mathcal{E}_1^{\prime(G)}\circ\mathcal{U}_1(\theta_1)
(\rho_{\rm in})\Bigr].
\end{aligned}
\label{eq:lcqem_zne_identity}
\end{equation}
\endgroup

\medskip
\noindent\textup{(iii) Recovery by inversion.}
Under the SPL assumptions in (ii), if each learned layer channel
$\mathcal{E}_l'$ is invertible, then
\begingroup\small
\begin{equation}
\begin{aligned}
&\operatorname{Tr}\!\Bigl[
O\,(\mathcal{E}_L')^{-1}\circ\mathcal{E}_L\circ
\mathcal{U}_L(\theta_L)\\
&\qquad\circ\cdots\circ
(\mathcal{E}_1')^{-1}\circ\mathcal{E}_1\circ
\mathcal{U}_1(\theta_1)(\rho_{\rm in})\Bigr]\\
={}&\operatorname{Tr}\!\Bigl[
O\,\mathcal{U}_L(\theta_L)\circ\cdots\circ
\mathcal{U}_1(\theta_1)(\rho_{\rm in})\Bigr].
\end{aligned}
\label{eq:lcqem_pec_identity}
\end{equation}
\endgroup
\end{theorem}

Part~(i) follows by expressing each arbitrary-angle Pauli rotation channel
as an exact linear combination of the four corresponding Clifford-angle channels~\cite{zhang2026enhancingclassicalsimulationnoisy}.
Since SPL channels are probabilistic mixtures of Pauli operations, the additional
noise $\mathcal{E}_l^{\prime(G-1)}$ in part~(ii) can be implemented by inserting
Pauli operations sampled from the learned model, yielding TENL-assisted
ZNE~\cite{kimEvidenceUtilityQuantum2023,vandenbergProbabilisticErrorCancellation2023}.
For TENL-assisted PEC, quasiprobability sampling implements the action of
the learned inverse channels $(\mathcal{E}_l')^{-1}$ in part~(iii) on target
expectation values~\cite{temmeErrorMitigationShortDepth2017,endoPracticalQuantumError2018,vandenbergProbabilisticErrorCancellation2023}.
The proofs are given in Appendix~\ref{app:equivalent_channel_proofs}.

The Clifford-angle family contains $4^L|\mathcal{S}_O|$ circuit--Pauli pairs,
so we use a finite random sample for training.
A polynomial number of pairs suffices in principle because the physical noise
model has only $\mathrm{poly}(n,L)$ noise rates.
Rates that do not affect the target expectation values need not be learned.
For example, if the target expectation values depend on several noise rates
only through their sum, only that sum needs to be learned
(Fig.~\ref{fig:lcqem_workflow}(f)).
For each sampled pair, classical stabilizer simulation computes the ideal
expectation value $s_m$ and the corresponding row of $M$ in time polynomial
in $n$ and $L$. We use these quantities to screen the sampled pairs before
running the retained circuits on quantum hardware
(Sec.~\ref{sec:learning_spl_parameters}).
In numerical tests, models trained on far fewer pairs than candidate noise
rates accurately reproduce the noisy expectation values of the target circuits
(Sec.~\ref{sec:results_large_scale_validation}).
Appendix~\ref{app:lcqem_resource_sensitivity} examines how prediction
accuracy depends on the number of Clifford training circuits and the number
of measurement shots per circuit--Pauli pair.

\subsection{Resource {consumption} advantages of TENL}
\label{sec:resource_advantages}

TENL-assisted PEC can reduce the sampling overhead compared with conventional PEC
based on the physical noise model. For channel-by-channel inversion of an SPL
model, conventional PEC requires $\mathcal{O}(\Gamma^2\varepsilon^{-2})$ samples
to estimate an expectation value to accuracy $\varepsilon$
(Appendix~\ref{app:qem_background_details}), where
$\Gamma=e^{2\sum_{l,k}\lambda_{l,k}}$ is the $\ell_1$ norm of the
quasiprobability decomposition of the inverse noise
(Appendix~\ref{app:lcqem_pec_vs_pec}).
For TENL-assisted PEC, a target-equivalent model can omit noise components
that do not affect the target expectation values, thereby reducing the
sampling overhead
$\Gamma^2$~\cite{temmeErrorMitigationShortDepth2017,endoPracticalQuantumError2018,vandenbergProbabilisticErrorCancellation2023,piveteauQuasiprobabilityDecompositionsReduced2022,Scheiber_2025}.
We illustrate this reduction numerically using two instances of the running Ising
example: a 6-qubit chain with four Trotter steps and a 9-qubit $3\times3$
lattice with three steps. With SPL noise after each native controlled-$Z$
gate, we learn models for the local observables $Z_i$ from classically
computed noisy training expectation
values~\cite{doi:10.1126/sciadv.adk4321,shaoSimulatingNoisyVariational2024,fontanaClassicalSimulationsNoisy2025,rudolphPauliPropagationComputational2025}.
The calculated sampling overhead of TENL-assisted PEC is smaller than that
of PEC based on the physical noise model by factors of $2.5$ and $9.0$,
respectively (Table~\ref{tab:app_pec_noise_compare} in
Appendix~\ref{app:lcqem_pec_vs_pec}).
The learned and physical models also give closely matching noisy local
expectation values at different noise gain factors
(Sec.~\ref{sec:results_large_scale_validation}).

We compare TENL-assisted PEC with LBPEC using a first-order truncation of the
significant-error ansatz~\cite{strikisLearningBasedQuantumError2021}.
The retained circuits have either no Pauli insertions or insertions after a
single two-qubit gate, and LBPEC learns coefficients for a linear combination
of their noisy expectation values.
In this comparison, the number of these coefficients is of
the same order as $M_{\rm noise}$, the number of noise rates learned in TENL.
At a fixed error rate per gate, for Trotter circuit families satisfying the
conditions in Appendix~\ref{app:pec_lbpec_details}, both TENL-assisted PEC and
any LBPEC estimator based on Pauli insertions that achieves a small error for
all circuits in the family require a sampling overhead exponential in the
number of qubits.
Under the assumptions of Theorem~\ref{thm:target_equivalence_consequences},
TENL-assisted PEC is unbiased.
When the error rate per gate decreases with the system size so that the total
noise accumulated in the circuit remains bounded,
TENL-assisted PEC then remains unbiased with an
$\mathcal{O}(1)$ sampling overhead, whereas the tested LBPEC scheme retains a bias
bounded below by a positive constant over the tested circuit sizes
(Fig.~\ref{fig:app_lbpec_worst_case} in
Appendix~\ref{app:lbpec_vanishing_error_rate}).

A target-equivalent model learned by TENL can also classically generate the
noisy expectation values of Clifford training circuits required by
learning-based QEM, such as
vnCDR~\cite{czarnikErrorMitigationClifford2021,loweUnifiedApproachDatadriven2021},
LBPEC~\cite{strikisLearningBasedQuantumError2021}, and
Clifford perturbation data regression (CPDR)~\cite{zhangCliffordPerturbationApproximation2024}.
For the first-order LBPEC scheme considered here, directly acquiring the
training data requires quadratically many distinct noisy circuits on quantum
hardware, whereas TENL requires only linearly many for model learning and
validation.
Both scalings are with respect to the number of Pauli-insertion
locations~\cite{chenScalableQuantumError2025}.

\subsection{Experimental demonstration of TENL-assisted ZNE for Trotterized
Ising dynamics}
\label{sec:results_hardware_zne}
\label{sec:hardware_noise_learning}
\label{sec:hardware_zne}

\begin{figure*}[t]
  \centering
  \includegraphics[width=0.88\textwidth]{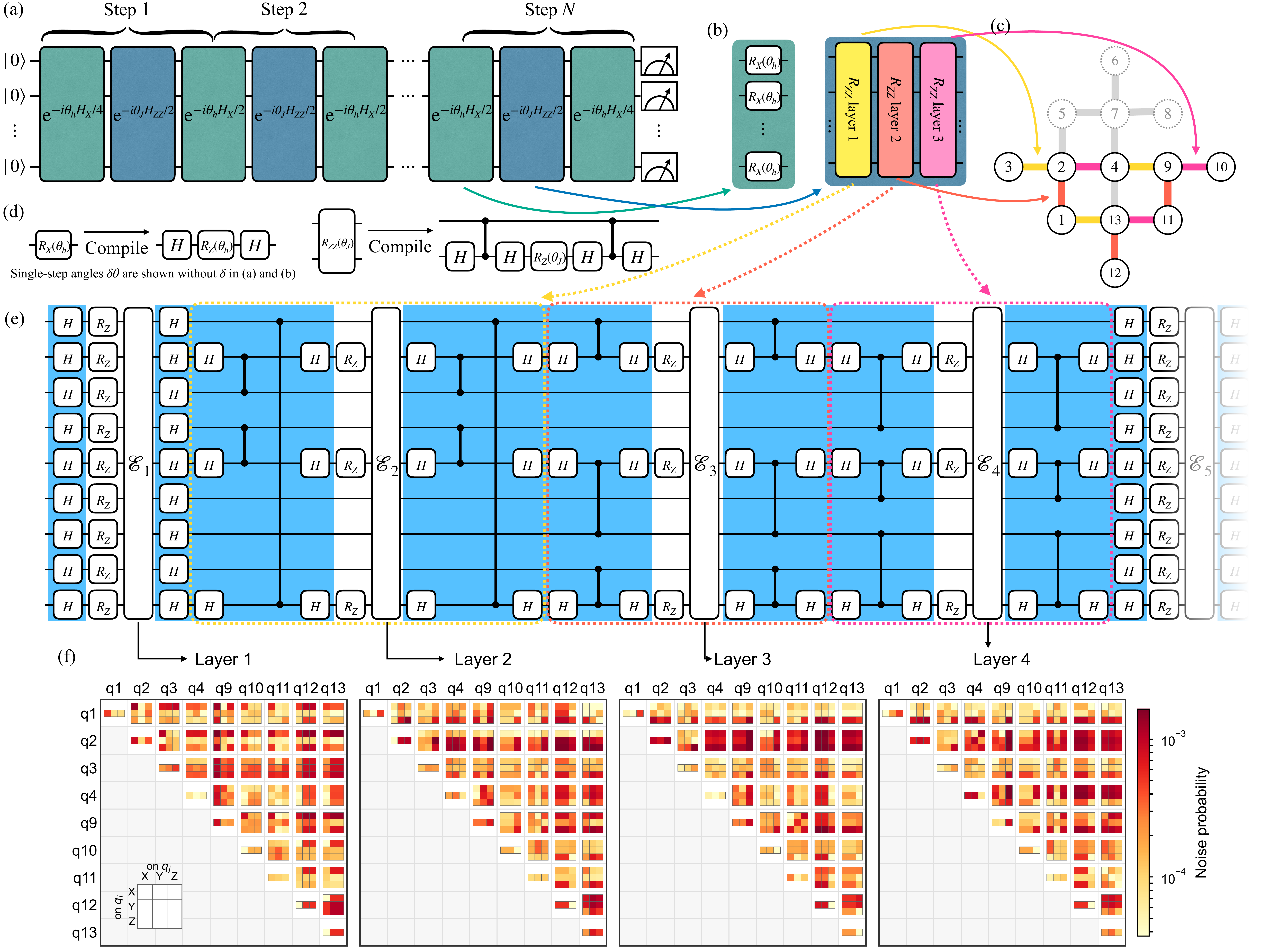}
  \caption{
  \justifying
  Circuit layout, native compilation, and learned model in the experiment.
  (a) Second-order symmetric Trotter formula for the transverse-field Ising
  evolution. (b) Scheduling of the Ising interactions into three patterns of
  parallel $R_{ZZ}$ rotations. (c) Connected 9-qubit subgraph of the 13-qubit
  superconducting quantum processor; colored edges indicate the three
  interaction patterns. (d) Compilation of the $R_X$ and $R_{ZZ}$ rotations
  into Hadamard, $R_Z$, and controlled-$Z$ gates.
  (e) Organization of the compiled circuit into Clifford layers and $R_Z$
  rotation layers, with noise locations $\mathcal{E}_1,\mathcal{E}_2,\ldots$.
  (f) Learned elementary Pauli-error probabilities
  $p_{l,k}=1-\omega_{l,k}'$ for $\mathcal{E}_1$--$\mathcal{E}_4$, the first
  four of the $13$ noise locations in the circuit with $N=3$ Trotter steps; the
  remaining nine locations are included in the learned model but not shown.
  Diagonal strips show the weight-one $X$, $Y$, and $Z$ components, and each
  upper-triangular $3\times3$ block shows the nine weight-two components for one
  unordered qubit pair; the weight-two candidates include pairs that are not
  directly coupled, and lower-triangular duplicates are omitted. The
  logarithmic color scale is clipped to the pooled $5$th and $99$th
  percentiles, with exact zeros displayed at $10^{-12}$; the lightest colors
  therefore do not necessarily indicate vanishing error probabilities.
  }
  \label{fig:hardware_circuit}
\end{figure*}

We experimentally demonstrate TENL-assisted ZNE for the transverse-field
Ising dynamics introduced above.
The experiment uses nine connected qubits of a 13-qubit superconducting
quantum processor, with the Ising interaction graph matching their native
connectivity (Fig.~\ref{fig:hardware_circuit}(c)).
We implement the second-order Trotter circuits with total rotation angles
$\theta_h=\theta_J=-2$ and take the average longitudinal magnetization
$M_Z=\frac{1}{n}\sum_{i=1}^{n}Z_i$, with $n=9$, as the target observable.
To implement these circuits, the transverse-field rotations are applied in
parallel, and the Ising interactions in each Trotter step are scheduled into
three patterns of non-overlapping qubit pairs
(Fig.~\ref{fig:hardware_circuit}(b)).
The circuits are compiled into the native gate set $\{H,R_Z,\mathrm{C}Z\}$
(Fig.~\ref{fig:hardware_circuit}(d))~\cite{PhysRevA.96.022330,krantzQuantumEngineersGuide2019}.

For circuits with $N\in\{2,3,4,5\}$ Trotter steps, we follow the workflow in
Fig.~\ref{fig:lcqem_workflow} and learn a separate model for each compiled
target circuit from $40$ Clifford training circuits.
Figure~\ref{fig:hardware_circuit}(f) illustrates the learned error probabilities
for the circuit with $N=3$.
We use the learned model to amplify noise by sampling and inserting Pauli
operations at every noise
location~\cite{kimEvidenceUtilityQuantum2023,vandenbergProbabilisticErrorCancellation2023},
with noise gain factors $G\in\{1,1.2,1.4,1.6,1.8,2,3\}$.
For each fixed $N$, we apply global readout-error mitigation (REM) and fit the
measured $\langle M_Z\rangle$ as a function of $G$ using four polynomial models
of degrees one to four and two exponential models,
$f_{\rm Exp1}(G)=ae^{bG}$ and $f_{\rm Exp2}(G)=ae^{bG+cG^2}$.
Each fit gives a zero-noise estimate at $G=0$.
The training, data acquisition, and analysis procedures are described in
Secs.~\ref{sec:learning_spl_parameters} and~\ref{sec:methods_hardware_readout}.

Figure~\ref{fig:hardware_two_stage_extrapolation}(a)--(d) shows how the
zero-noise estimates vary across the six extrapolation models
(Sec.~\ref{sec:methods_hardware_readout}).
For these data, single-exponential extrapolation yields estimates close to
the noiseless circuit values, consistent with previous experimental
observations~\cite{kimEvidenceUtilityQuantum2023}.
With Exp1, TENL-assisted ZNE reduces absolute deviations relative to the
corresponding noiseless circuit values from $0.131$--$0.164$ for the
REM-corrected estimates at $G=1$ to $5.9\times10^{-4}$--$6.4\times10^{-3}$,
a reduction of more than an order of magnitude for all four Trotter step
numbers.
Further dataset-wise results for $\theta_h=\theta_J=-2$ and
$\theta_h=\theta_J=-1$ are reported in
Appendix~\ref{app:hardware_dataset_overview}
(Fig.~\ref{fig:app_hardware_zne_dataset_overview}).

\begin{figure*}[t]
  \centering
  \includegraphics[width=\textwidth]{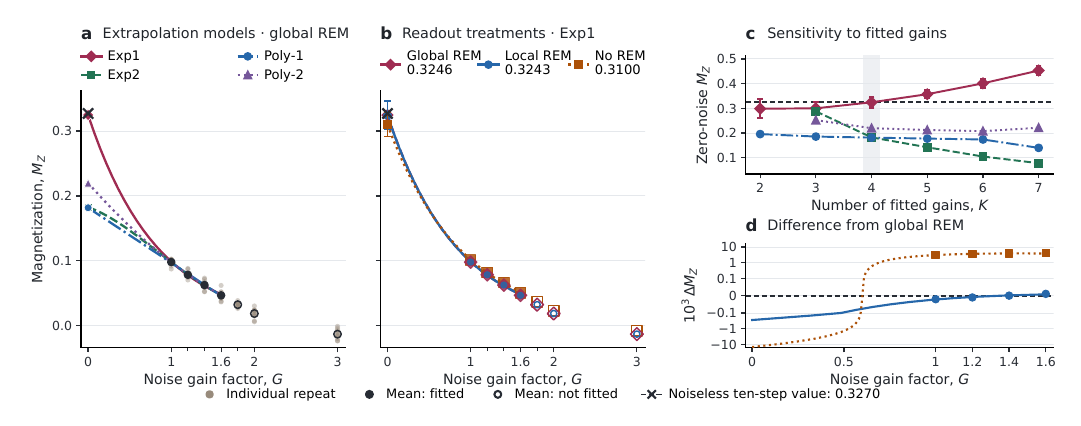}
  \caption{
  \justifying
  TENL-assisted ZNE for the circuit with $N=10$, $\theta_h=\theta_J=-2$, and
  $180$ native controlled-$Z$ gates. All estimates use $12$ repeated
  data sets at each noise gain factor. The primary fits in (a) and (b) use the
  four smallest noise gain factors ($K=4$), $G\in\{1,1.2,1.4,1.6\}$.
  (a) Comparison of the Exp1, Exp2, Poly-1, and Poly-2 models after global
  REM.
  (b) Exp1 estimates with global REM, local REM, and no REM.
  (c) Zero-noise estimates obtained from fits to the $K=2,\ldots,7$ smallest
  values of $G$. At $K=2$, only the two-parameter Exp1 and Poly-1 models are
  shown. The two-parameter fits at $K=2$ and the three-parameter fits at $K=3$
  have zero residual degrees of freedom.
  (d) Differences relative to global REM on a symmetric logarithmic scale
  that is linear for $|\Delta M_Z|<10^{-4}$.
  Exp1 error bars in (b) and (c) denote $1\sigma$ uncertainties from $1000$
  parametric resamples. The crosses in (a) and (b) and the horizontal dashed
  line in (c) mark the noiseless ten-step value, $0.3270$.
  }
  \label{fig:hardware_zne_step10}
\end{figure*}

We further test TENL-assisted ZNE on a deeper circuit with $N=10$, containing
up to $180$ native controlled-$Z$ gates
(Fig.~\ref{fig:hardware_zne_step10}).
After local REM, fitting the data at the four smallest noise gain factors
with Exp1 gives a zero-noise estimate of $0.3243\pm0.0216$.
This estimate agrees with the corresponding noiseless value $0.3270$ within
the $1\sigma$ uncertainty, demonstrating that TENL-assisted ZNE remains
effective at a depth of $60$ two-qubit gate layers.
This matches the maximum two-qubit gate depth reported by Kim
et al.~\cite{kimEvidenceUtilityQuantum2023}.
Processing the same measurement data with global REM gives a consistent
estimate, indicating comparable performance of local and global REM in this
nine-qubit experiment.

\subsection{Trotter-error extrapolation of TENL-assisted ZNE estimates}
\label{sec:sequential_extrapolation}

The zero-noise estimates in Sec.~\ref{sec:results_hardware_zne} still contain
Trotter error.
This algorithmic error can be mitigated by extrapolating expectation values to
zero Trotter step size~\cite{endoMitigatingAlgorithmicErrors2019,rendonImprovedAccuracyTrotter2024,watsonExponentiallyReducedCircuit2025,mohammadipourDirectAnalysisZNE2025}.
For the second-order symmetric Trotter formula in
Eq.~\eqref{eq:ising_trotter_step}, the Trotter error at fixed total evolution
time can be expanded in even powers of
$x=1/N$~\cite{suzukiGeneralTheoryFractal1991,hatanoFindingExponentialProduct2005,childsTheoryTrotterError2021}.
We therefore fit the four Exp1 estimates for $N\in\{2,3,4,5\}$ with quadratic,
quartic, and sixth-order even polynomials in $x$ and extrapolate to $x=0$ to
estimate the magnetization under exact time evolution.

\begin{figure*}[t]
  \centering
  \includegraphics[width=0.98\textwidth]{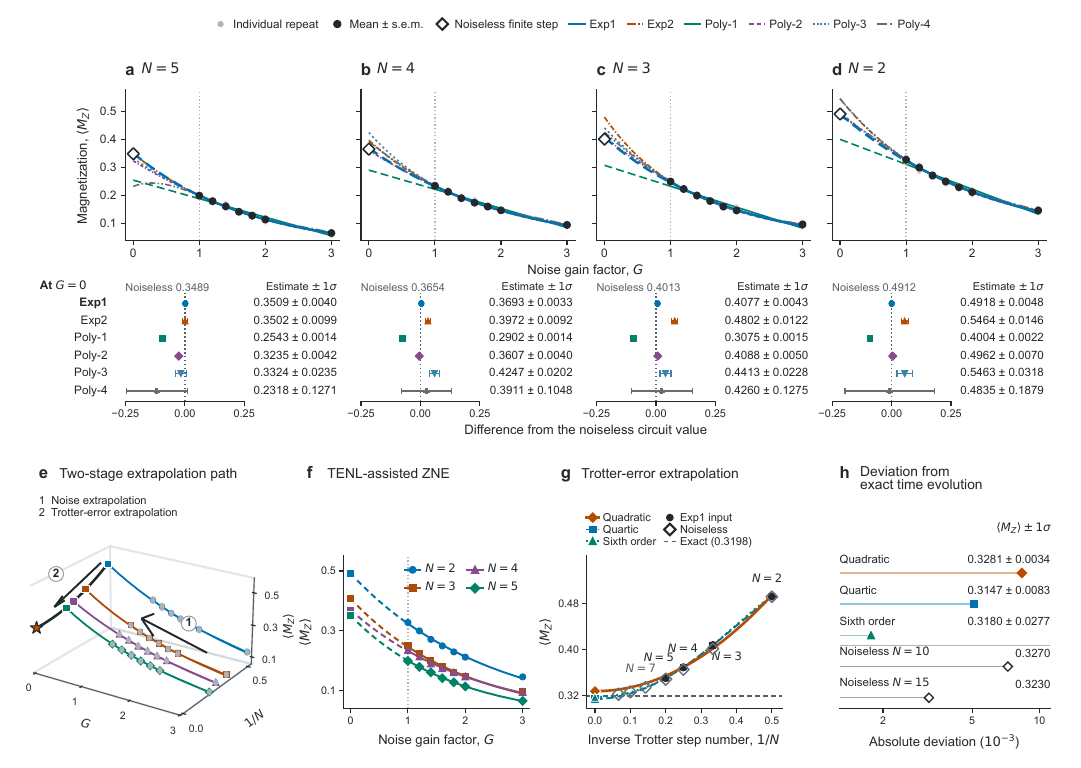}
  \caption{
  \justifying
  Two-stage extrapolation of hardware noise and Trotter error for
  $\theta_h=\theta_J=-2$.
  (a)--(d) TENL-assisted ZNE at fixed Trotter step numbers $N=5,4,3,2$.
  Gray points show $12$ independent repeated estimates of the expectation value
  after global readout-error mitigation at each noise gain factor $G$. Each estimate averages over $1024$ independently
  randomized circuits with inserted and twirling Pauli gates and $32$
  measurement shots per circuit.
  Black markers show the mean $\pm$ standard error of the mean (s.e.m.) over
  the repeats.
  Colored curves show polynomial (Poly-1--Poly-4), single-exponential (Exp1),
  and quadratic-exponent (Exp2) fits.
  Open diamonds mark the noiseless values of the $N$-step circuits, which are
  not used in the fits.
  The plots below (a)--(d) show the differences between the six estimates
  at $G=0$ and the corresponding noiseless circuit values.
  Error bars denote $1\sigma$ uncertainties from $1000$ parametric resamples.
  (e) Workflow: extrapolation $G\to0$ at each fixed $N$, followed by
  extrapolation $1/N\to0$.
  (f) The four Exp1 curves and their estimates at $G=0$ from (a)--(d); only
  these estimates enter the Trotter-error extrapolation.
  (g) Quadratic, quartic, and sixth-order fits of the four Exp1 estimates
  versus $x=1/N$.
  The horizontal dashed line marks the expectation value under exact time
  evolution, which is not used in the fits.
  (h) Absolute deviations from the expectation value under exact time
  evolution for the three extrapolated estimates and the noiseless
  circuit values at $N=10$ and $N=15$.
  }
  \label{fig:hardware_two_stage_extrapolation}
\end{figure*}

Figure~\ref{fig:hardware_two_stage_extrapolation}(e)--(h) summarizes the second-stage extrapolation.
The quadratic, quartic, and sixth-order fits give $0.3281\pm0.0034$,
$0.3147\pm0.0083$, and $0.3180\pm0.0277$, respectively.
They deviate from the expectation value $0.3198$ under exact time evolution,
which is not used in the fits, by $8.3\times10^{-3}$, $5.1\times10^{-3}$, and
$1.8\times10^{-3}$.
Using circuits with at most five Trotter steps, the quadratic extrapolation
reaches an absolute error comparable to the $7.2\times10^{-3}$ Trotter error
of a noiseless 10-step circuit.
We also apply the two-stage extrapolation to another parameter setting,
$\theta_h=\theta_J=-1$, with results shown in
Fig.~\ref{fig:app_two_stage_minus_one} of
Appendix~\ref{app:hardware_details}.

\subsection{Numerical demonstration on larger circuits}
\label{sec:results_large_scale_validation}

\begin{figure*}[htbp!]
  \centering
  \includegraphics[width=0.98\textwidth]{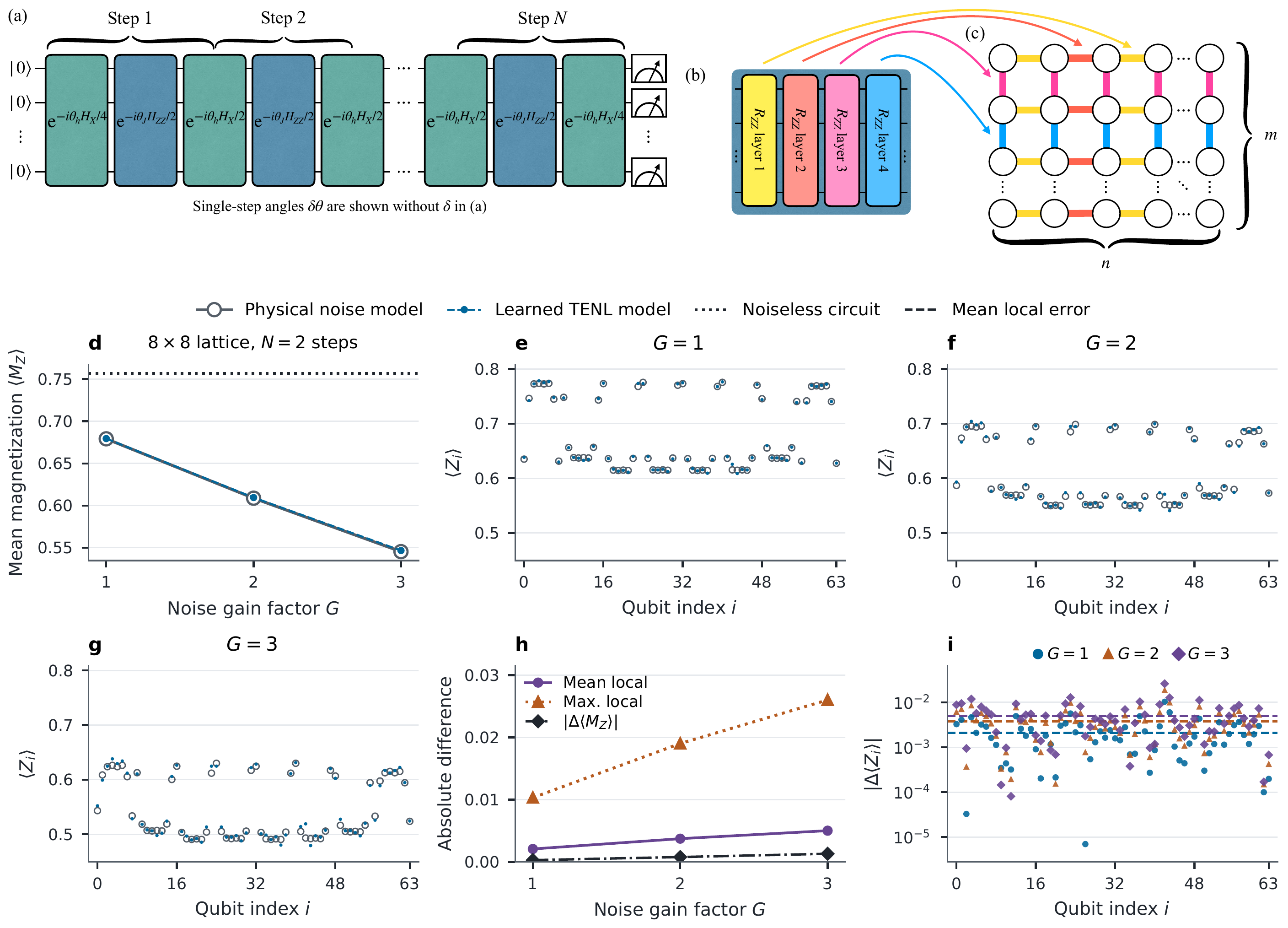}
  \caption{
  \justifying
  Numerical demonstration of TENL for an $8\times8$ lattice with $N=2$ Trotter
  steps, $\theta_h=\theta_J=-2$, and error probability $\gamma=10^{-3}$.
  (a) Second-order symmetric Trotter sequence at fixed total evolution time;
  the field half-layers and interaction layers use rotation angles
  $\theta_h/(2N)$ and $\theta_J/N$, respectively, as in
  Eq.~\eqref{eq:ising_trotter_step}. (b) Partition of the interaction layer
  into four parallel $R_{ZZ}$ layers. (c) Rectangular nearest-neighbor
  interaction graph; gates of the same color act on disjoint qubit pairs.
  (d) Average longitudinal magnetization under the physical noise model and the
  learned model for $G=1,2,3$; the dotted line denotes the noiseless value.
  (e)--(g) Local expectation values $\langle Z_i\rangle$ under the two models
  at the three noise gain factors. (h) Mean and maximum of
  $|\Delta\langle Z_i\rangle|$ over $i$, and $|\Delta\langle M_Z\rangle|$, as
  functions of $G$. (i) Absolute differences $|\Delta\langle Z_i\rangle|$ at
  $G=1,2,3$. Colors and marker shapes distinguish the three noise gain factors,
  and the dashed lines show the corresponding means over all qubits.
  }
  \label{fig:large_scale_validation}
\end{figure*}

To evaluate TENL at larger circuit sizes, we simulate the same type of
Trotterized Ising circuit on two-dimensional square lattices with up to $64$
qubits.
Figure~\ref{fig:large_scale_validation} shows an $8\times8$ example with
$N=2$ Trotter steps and total rotation angles $\theta_h=\theta_J=-2$.
An SPL channel models the noise after each native controlled-$Z$ gate.
The included single-qubit and two-qubit elementary Pauli channels have
error probabilities $\gamma=10^{-3}$ and $\gamma/10$, respectively.
We learn an SPL model from $60$ Clifford training circuits, using $2048$
measurement shots per noisy training expectation value.

Figure~\ref{fig:large_scale_validation} compares the noisy expectation values
of the average longitudinal magnetization $M_Z$ and the local observables
$Z_i$ under the learned and physical noise models at noise gain factors
$G=1,2,3$.
At all three noise gain factors, the learned model predicts the noisy local
magnetizations $\langle Z_i\rangle$ with absolute errors mostly between
$10^{-4}$ and $10^{-2}$.
The expectation values under both models are computed deterministically
using sparse Pauli dynamics (SPD)~\cite{10.1063/5.0269149,doi:10.1126/sciadv.adk4321,begusicRealTimeOperatorEvolution2025}, with truncation errors below $10^{-4}$
for every expectation value shown (Appendix~\ref{app:spd_details}).
Similar agreement is observed for other lattice sizes and Trotter step
numbers (Fig.~\ref{fig:app_large_scale_validation} in
Appendix~\ref{app:spd_details}).

\section{Discussion}

We have introduced TENL to learn noise models tailored to a specified circuit
family, input state, and target observable.
Under the assumptions of Theorem~\ref{thm:target_equivalence_consequences},
a target-equivalent SPL model supports noise amplification and inversion
without requiring recovery of the physical noise rates.
Our hardware experiments demonstrate TENL-assisted ZNE and its combination
with Trotter-error extrapolation to mitigate both physical and algorithmic
errors~\cite{endoMitigatingAlgorithmicErrors2019,watsonExponentiallyReducedCircuit2025,mohammadipourDirectAnalysisZNE2025}.
Numerical simulations further show that TENL accurately predicts noisy target
expectation values at the original and amplified noise levels using a small
set of Clifford training circuits and a modest number of measurement shots
per noisy training expectation value.

Compared with SPL noise model learning in which all occurrences of the same layer are assumed to share the same noise model~\cite{vandenbergProbabilisticErrorCancellation2023,van_den_Berg_2024,kimEvidenceUtilityQuantum2023},
TENL uses noisy expectation values from complete Clifford training circuits, and it assigns a different noise channel to each layer occurrence.
Unlike learning-based QEM methods that directly learn a map for estimating
noiseless expectation values from noisy
ones~\cite{czarnikErrorMitigationClifford2021,loweUnifiedApproachDatadriven2021,strikisLearningBasedQuantumError2021},
TENL provides an explicit noise model that can also classically generate noisy
expectation values of Clifford training circuits for these methods.
By fitting noisy Clifford training expectation values, TENL can automatically
omit noise components that do not affect the target expectation values,
potentially reducing the sampling overhead of TENL-assisted PEC.
This differs from locality-based PEC, which excludes contributions from errors
outside the observable's light cone~\cite{tran2023localityerrormitigationquantum}.

For further work, we would like to address non-Markovian noise, adaptive
selection of Clifford training circuits, drift tracking, and optimization
of target-equivalent models for lower sampling overhead.

\section{Methods}
\label{sec:methods}

\subsection{Details of TENL learning}
\label{sec:learning_spl_parameters}

\paragraph{Sampling Clifford training circuits.}
To sample the Clifford training circuits introduced in
Sec.~\ref{sec:results_learning_equivalent}, we decompose each Pauli rotation
channel into four Clifford-angle
channels~\cite{zhang2026enhancingclassicalsimulationnoisy}.
For $\mathcal{R}_{P}(\theta)(\rho)=e^{-i\theta P/2}\rho e^{i\theta P/2}$,
\begin{equation}
  \mathcal{R}_{P}(\theta)
  =
  \sum_{s=0}^{3}a_s(\theta)\mathcal{R}_{P}(s\pi/2),
  \label{eq:clifford_angle_channel_decomposition}
\end{equation}
where, with $d(\theta)=|\sin\theta|+|\cos\theta|$,
\begin{equation}
\begin{aligned}
  a_0(\theta) &=
  \frac{|\cos\theta|}{2d(\theta)}+\frac{\cos\theta}{2}, &
  a_2(\theta) &=
  \frac{|\cos\theta|}{2d(\theta)}-\frac{\cos\theta}{2},\\
  a_1(\theta) &=
  \frac{|\sin\theta|}{2d(\theta)}+\frac{\sin\theta}{2}, &
  a_3(\theta) &=
  \frac{|\sin\theta|}{2d(\theta)}-\frac{\sin\theta}{2}.
\end{aligned}
\label{eq:clifford_decomposition_coefficients}
\end{equation}
At each layer $l$, the Clifford angle is sampled independently from a
distribution adapted to the target angle $\theta_l$: for $s\in\{0,1,2,3\}$, we
choose $\phi_l=s\pi/2$ with probability
\begin{equation}
  p_s^{(l)}
  =
  \frac{|a_s(\theta_l)|}
  {\sum_{s'=0}^{3}|a_{s'}(\theta_l)|}.
  \label{eq:clifford_angle_sampling}
\end{equation}
This distribution favors the Clifford angles with larger weights in the
decomposition of the target angle.
For each sampled angle vector and each $P_m\in\mathcal{S}_O$, we retain the pair
$(\bm{\phi}^{(m)},P_m)$ only if its ideal expectation value $s_m$ in
Eq.~\eqref{eq:results_ideal_training_response} is nonzero, and hence equal to
$\pm1$; the $M_{\rm row}$ retained pairs index the rows of the learning matrix.
In all reported fits, $\mathcal{K}_l$ contains all non-identity Pauli
operators of weight at most two, including weight-two operators on qubit pairs
without a direct coupling on the processor.

\paragraph{Learning matrix.}
Because $C(\bm{\phi}^{(m)})$ is Clifford, backward propagation maps $P_m$ to a
signed Hermitian Pauli operator at every layer. We define the Pauli path by
\begin{equation}
  Q_L^{(m)}=P_m,
  \qquad
  Q_{l-1}^{(m)}
  =
  U_l(\phi_l^{(m)})^\dagger
  Q_l^{(m)}
  U_l(\phi_l^{(m)}),
  \label{eq:pauli_path_definition}
\end{equation}
for $l=L,L-1,\ldots,1$, so that
$s_m=\tr{Q_0^{(m)}\rho_{\rm in}}=\pm1$.
The Heisenberg action of the elementary Pauli channel $\mathcal{E}_{l,k}$ in
Eq.~\eqref{eq:spl_noise_model} on a Pauli operator $Q$ is
\begin{equation}
  \mathcal{E}_{l,k}^\dagger(Q)
  =
  \begin{cases}
    Q, & [Q,P_{l,k}]=0,\\
    (2\omega_{l,k}-1)Q, & \{Q,P_{l,k}\}=0.
  \end{cases}
  \label{eq:pauli_noise_heisenberg_action}
\end{equation}
Therefore the noisy expectation value of the $m$th pair is
\begin{equation}
\begin{aligned}
  f_m
  &:=
  \tr{
  P_m\,
  \widetilde{\mathcal{C}}(\bm{\phi}^{(m)})(\rho_{\rm in})
  }  \\
  &=
  \left[
  \prod_{l=1}^{L}
  \prod_{k\in\mathcal{K}_l:\{Q_l^{(m)},P_{l,k}\}=0}
  (2\omega_{l,k}-1)
  \right]
  \tr{Q_0^{(m)}\rho_{\rm in}} .
\end{aligned}
\label{eq:noisy_training_expectation_product}
\end{equation}
Using $2\omega_{l,k}-1=e^{-2\lambda_{l,k}}$ and
$|\tr{Q_0^{(m)}\rho_{\rm in}}|=1$, we obtain
\begin{equation}
  \log |f_m|
  =
  -2
  \sum_{l=1}^{L}
  \sum_{k\in\mathcal{K}_l}
  M_{m,(l,k)}\lambda_{l,k},
  \label{eq:log_linear_training_equation}
\end{equation}
where
\begin{equation}
  M_{m,(l,k)}
  =
  \begin{cases}
    1, & \{Q_l^{(m)},P_{l,k}\}=0,\\
    0, & [Q_l^{(m)},P_{l,k}]=0.
  \end{cases}
  \label{eq:learning_matrix_entry}
\end{equation}
Stacking the $M_{\rm row}$ equations gives the binary learning matrix
$M\in\{0,1\}^{M_{\rm row}\times M_{\rm noise}}$ and the NNLS problem in
Eqs.~\eqref{eq:lcqem_linear_system} and~\eqref{eq:lcqem_nnls}, whose solution
defines the learned channels by replacing $\omega_{l,k}$ in
Eq.~\eqref{eq:spl_noise_model} with
$\omega_{l,k}'=(1+e^{-2\hat{\lambda}_{l,k}})/2$.

\paragraph{Screening before execution.}
The circuit structure, the sampled Clifford angles, the Pauli terms, the
candidate generators, and the input state are all known classically.
For each sampled pair, $s_m$ and the corresponding row of $M$ are therefore
obtained by propagating $P_m$ backward through the Clifford circuit with the
stabilizer formalism, at a cost polynomial in $n$ and
$L$~\cite{gottesmanHeisenbergRepresentationQuantum1998,aaronsonImprovedSimulationStabilizer2004b}.
This allows us to screen the sampled pairs before any circuit is executed,
discarding pairs with $s_m=0$ and reducing linear dependence among the rows of
$M$, without enumerating the Clifford-angle family.
Only the retained Clifford circuits are executed, and Pauli expectation values
that can be measured simultaneously are estimated from the same measurement
records.

\subsection{Experimental implementation, TENL training, and extrapolation
analysis}
\label{sec:methods_hardware_readout}

\paragraph{Circuits.}
The processor, the selected 9-qubit subgraph, the interaction scheduling, and
the native compilation are described in Sec.~\ref{sec:results_hardware_zne}
and Fig.~\ref{fig:hardware_circuit}; the non-consecutive physical-qubit labels
follow the native device numbering.
For the circuit with $N=10$, native compilation yields $60$ scheduled
controlled-$Z$ sublayers, each containing at most three parallel
controlled-$Z$ gates, and hence at most $180$ native controlled-$Z$ gates.
Adjacent Clifford operations in each compiled circuit are grouped into Clifford
layers, and the noise of each layer is represented by an SPL channel placed
after the layer, as in Eq.~\eqref{eq:results_general_noisy_pqc}.

\paragraph{TENL training.}
For each compiled target circuit, we sample candidate Clifford training
circuits and screen them as described in Sec.~\ref{sec:learning_spl_parameters},
retaining $40$ circuits.
Each noisy Clifford expectation value is estimated by averaging over $512$ independently
sampled Pauli-twirled realizations of the circuit, with $32$ measurement shots
per realization.
After applying REM, the noise rates are obtained by solving the NNLS problem in
Eq.~\eqref{eq:lcqem_nnls}.
Learning one model therefore uses $40\times512\times32=655{,}360$ measurement
shots.

\paragraph{Noise amplification.}
For a noise gain factor $G\geq1$, the processor provides the native noise at
$G=1$, and additional Pauli operations sampled from
$\mathcal{E}_l^{\prime(G-1)}$ are inserted at every noise location.
Averaging the measurement outcomes over these randomized circuits gives an estimate of the
noisy target expectation value at gain $G$.
At each gain, we acquire $12$ independent repeated estimates, each averaged
over $1024$ independently randomized circuits with inserted and twirling Pauli
gates and $32$ measurement shots per circuit, so that each gain uses
$12\times1024\times32=393{,}216$ measurement shots.
Only $G\geq1$ is implemented on the processor; the estimate at $G=0$ is
obtained by extrapolation.

\paragraph{Zero-noise extrapolation.}
For each value of $N$, we fit the measured expectation values at $G\geq1$ with
the polynomial models
$f_{\mathrm{Poly}\text{-}d}(G)=\sum_{k=0}^{d}c_kG^k$ for $d\in\{1,2,3,4\}$,
the single-exponential model $f_{\rm Exp1}(G)=a e^{bG}$, and the
quadratic-exponent model $f_{\rm Exp2}(G)=a e^{bG+cG^2}$.
The noiseless values of the $N$-step circuits are computed independently and
used only for comparison.
The Exp1 estimates enter the second-stage extrapolation, and the other five
models serve to check the dependence on the fit model.
The quoted $1\sigma$ uncertainties are obtained from $1000$ parametric
resamples of the repeated estimates.

\paragraph{Trotter-error extrapolation.}
In the second stage, we extrapolate the Exp1 estimates for $N\in\{2,3,4,5\}$
to zero step size.
With $x=1/N$, we perform ordinary unweighted least-squares fits with the even
polynomials $F_d(x)=\sum_{j=0}^{d/2}a_{2j}x^{2j}$ for $d\in\{2,4,6\}$.
The expectation value under exact time evolution is computed independently
and used only for comparison.
The first-stage uncertainties are propagated through these linear fits with a
diagonal input covariance matrix, which assumes independence across $N$ and
does not include correlations from shared calibrations or device drift.

\paragraph{Readout-error mitigation.}
Readout errors are calibrated by preparing computational-basis states and
estimating the conditional probabilities $p(y|x)$ of measuring the bit string
$y$ after preparing $x$.
For Figs.~\ref{fig:hardware_two_stage_extrapolation}
and~\ref{fig:app_two_stage_minus_one}, we use global observable-level REM
with the full $2^9\times2^9$ readout-response matrix to estimate
$\langle M_Z\rangle$ directly from the measurement counts.
For the comparison in Fig.~\ref{fig:hardware_zne_step10}, we process the
same measurement counts with global REM, with local REM, and without REM.
Local REM corrects each $\langle Z_i\rangle$ with its $2\times2$ calibration matrix; the corrected
magnetization is the average of the corrected $\langle Z_i\rangle$
values~\cite{maciejewskiMitigationReadoutNoise2020,nationScalableMitigationMeasurement2021,bravyiMitigatingMeasurementErrors2021}.
The calibration matrices and local REM correction formulas are reported in
Appendix~\ref{app:hardware_details}.

\section*{Data availability}

The data that support this study are available upon reasonable request.

\section*{Code availability}

The code that supports this study is available upon reasonable request.

\section*{Author contributions}
Ruiqi Zhang and Yi-Cong Zheng conceived the study. Ruiqi Zhang developed the
methodology. Ruiqi Zhang, Zhiwen Zong, and Rui-Cheng Guo developed the
experimental-control software. Yulei Ye optimized the experimental-control
software, and Ruiqi Zhang and Weixiao Sun developed the simulation software.
Zhenxing Zhang and Zhiwen Zong performed quantum-hardware measurements and
control, with Zhiwen Zong carrying out the parallel calibration of the
controlled-$Z$ gates. Ruiqi Zhang and Zhiwen Zong conducted the experiments.
Sainan Huai designed the superconducting quantum chip. Shengyu Zhang, Zhaohui
Wei, and Yi-Cong Zheng supervised the project. Ruiqi Zhang drafted the original manuscript, which was then substantially
revised by Shengyu Zhang and Zhaohui Wei. All authors reviewed and approved the final manuscript.

\section*{Competing interests}
The authors declare no competing interests.

\normalem
\bibliography{ref}
\ULforem

\onecolumngrid

\appendix

\section{Detailed Quantum Error Mitigation Background}
\label{app:qem_background_details}

This appendix collects detailed definitions of the quantum error mitigation
(QEM) protocols used or compared in this work. Their common goal is to estimate the noiseless target expectation value $\langle O(\bm{\theta})\rangle$ from
experimentally available noisy expectation values.

\paragraph{Zero-noise extrapolation.}
Zero-noise extrapolation (ZNE) estimates the noiseless expectation value by
measuring the same target circuit at several amplified noise levels and
extrapolating the resulting curve to the zero-noise limit. For the noisy circuit
model in Eq.~\eqref{eq:results_general_noisy_pqc}, using the gain-scaled
channels $\{\mathcal{E}_l^{(G)}\}$ defined in
Sec.~\ref{sec:results_equivalent_channel_guarantees}, the circuit at
noise-gain factor $G$ is
\begin{equation}
  \widetilde{\mathcal{C}}^{(G)}(\bm{\theta})
  =
  \mathcal{E}_L^{(G)}\circ\mathcal{U}_L(\theta_L)
  \circ\cdots\circ
  \mathcal{E}_1^{(G)}\circ\mathcal{U}_1(\theta_1),
  \label{eq:app_zne_noisy_circuit}
\end{equation}
where the original noisy circuit corresponds to $G=1$. The corresponding noisy
expectation value is
\begin{equation}
  f(G,\bm{\theta})
  =
  \Tr{
  O\,\widetilde{\mathcal{C}}^{(G)}(\bm{\theta})(\rho_{\rm in})
  } .
  \label{eq:app_zne_expectation}
\end{equation}
In practice, one chooses a set of accessible noise-gain factors
$\Lambda=\{G_1,\ldots,G_K\}$ with $1=G_1<G_2<\cdots<G_K$, obtains
finite-shot estimates of $\{f(G_k,\bm{\theta})\}_{k=1}^K$, and infers
$f(0,\bm{\theta})$ using polynomial fitting, exponential fitting, or
Richardson extrapolation
\cite{richardsonDeferredApproachLimit1927,Russo_2024,Schultz_2022,mohammadipourDirectAnalysisZNE2025}.
Physical implementations of noise scaling include
pulse stretching, unitary folding, and probabilistic noise amplification based
on learned Pauli noise models
\cite{temmeErrorMitigationShortDepth2017,liEfficientVariationalQuantum2017,dumitrescuCloudQuantumComputing2018,kandalaErrorMitigationExtends2019,giurgica-tironDigitalZeroNoise2020,kimEvidenceUtilityQuantum2023}.

\paragraph{Variable-noise Clifford data regression.}
Variable-noise Clifford data regression (vnCDR)
\cite{loweUnifiedApproachDatadriven2021} is a learning-based extension of ZNE.
It uses the estimator
\begin{equation}
  \widehat{\langle O(\bm{\theta})\rangle}
  =
  \sum_{k=1}^{K} c_k f(G_k,\bm{\theta}),
  \label{eq:app_vncdr_estimator}
\end{equation}
where the coefficients $\{c_k\}$ are learned from a training set of
near-Clifford circuits. Let
$\{\mathcal{C}(\bm{\phi}^{(m)})\}_{m=1}^{N_{\rm tr}^{\rm vnCDR}}$ denote the
vnCDR training circuits, which have the same structure as the target circuit
but contain only a classically tractable number of non-Clifford rotations.
Their noiseless expectation values can be computed
classically using stabilizer or near-stabilizer simulation methods
\cite{bravyiImprovedClassicalSimulation2016b,aaronsonImprovedSimulationStabilizer2004b}.
Let $\bm{c}_{\rm vnCDR}=(c_1,\ldots,c_K)^{\mathsf T}$. The coefficients are
obtained from
\begin{equation}
  \bm{c}_{\rm vnCDR}^{\star}
  \in
  \operatorname*{arg\,min}_{\bm{c}_{\rm vnCDR}\in\mathbb{R}^{K}}
  \sum_{m=1}^{N_{\rm tr}^{\rm vnCDR}}
  \left[
  \sum_{k=1}^{K} c_k f(G_k,\bm{\phi}^{(m)})
  -
  \langle O(\bm{\phi}^{(m)})\rangle
  \right]^2 .
  \label{eq:app_vncdr_least_squares}
\end{equation}
Thus vnCDR replaces a fixed extrapolation rule by a data-trained linear
estimator.

\paragraph{Probabilistic error cancellation.}
Probabilistic error cancellation (PEC) reconstructs the noiseless target
expectation value by sampling from a quasiprobability decomposition of the
inverse noise channel
\cite{temmeErrorMitigationShortDepth2017,endoPracticalQuantumError2018,
vandenbergProbabilisticErrorCancellation2023}. For an elementary Pauli channel
\begin{equation}
  \mathcal{E}(\rho)=\omega\rho+(1-\omega)P\rho P ,
  \qquad \omega>\frac{1}{2},
  \label{eq:app_pec_elementary_channel}
\end{equation}
the inverse map is
\begin{equation}
  \mathcal{E}^{-1}(\rho)
  =
  \frac{\omega}{2\omega-1}\rho
  -
  \frac{1-\omega}{2\omega-1}P\rho P .
  \label{eq:app_pec_elementary_inverse}
\end{equation}
This is not a physical channel, but it is a linear combination of physically
implementable Pauli operations. For a product of elementary Pauli channels, PEC
expands the product of inverse maps and samples the resulting noisy circuits
with signed weights. If the quasiprobability $\ell_1$ norm is $\Gamma_{\rm PEC}$,
then, for a Pauli observable with outcomes in $\{-1,+1\}$, the number of
independent PEC samples required to achieve additive accuracy $\varepsilon$ at
fixed confidence scales as
\begin{equation}
  \mathcal{O}\!\left(\Gamma_{\rm PEC}^{2}\varepsilon^{-2}\right).
  \label{eq:app_pec_sampling_cost}
\end{equation}
Equivalently, $\Gamma_{\rm PEC}^{2}$ is the nominal sampling-overhead factor
relative to direct estimation at the same target accuracy and confidence. This
sampling overhead typically grows with circuit depth and noise strength.

\paragraph{Learning-based probabilistic error cancellation (LBPEC).}
The learning-based QEM protocol of Strikis et al.
\cite{strikisLearningBasedQuantumError2021} learns the quasiprobability
distribution used for PEC. One practical realization is the significant-error
approach, which truncates the quasiprobability ansatz to a selected set of
error-mitigation configurations. Let
$\widetilde{\mathcal{C}}(\bm{\theta})$ denote the noisy target circuit. A
Pauli-insertion configuration $g_w$ specifies Pauli channels inserted after
selected noise locations, producing a modified noisy circuit
$g_w(\widetilde{\mathcal{C}}(\bm{\theta}))$. LBPEC estimates the noiseless
expectation value as
\begin{equation}
  \widehat{\langle O(\bm{\theta})\rangle}
  =
  \sum_{w=1}^{W} c_w
  \langle O_{\rm noisy}
  (g_w(\widetilde{\mathcal{C}}(\bm{\theta})))\rangle .
  \label{eq:app_lbpec_estimator}
\end{equation}
Let $\bm{c}_{\rm LBPEC}=(c_1,\ldots,c_W)^{\mathsf T}$. For the fixed observable
considered here, these coefficients are trained using $N_{\rm tr}$ Clifford
circuits $\{\mathcal{C}_j\}_{j=1}^{N_{\rm tr}}$ generated from the target
circuit family:
\begin{equation}
  \bm{c}_{\rm LBPEC}^{\star}
  \in
  \operatorname*{arg\,min}_{\bm{c}_{\rm LBPEC}\in\mathbb{R}^{W}}
  \sum_{j=1}^{N_{\rm tr}}
  \left[
  \sum_{w=1}^{W} c_w
  \langle O_{\rm noisy}(g_w(\widetilde{\mathcal{C}}_j))\rangle
  -
  \langle O(\mathcal{C}_j)\rangle
  \right]^2 .
  \label{eq:app_lbpec_least_squares}
\end{equation}
For a truncation to order $k$, each retained configuration has Pauli
insertions after at most $k$ two-qubit
gates~\cite{strikisLearningBasedQuantumError2021}.
The retained set is
\begin{equation}
  \{g_1\}\cup\{g_q:q\in\mathcal{S}_{\rm ins}\},
  \qquad
  |\mathcal{S}_{\rm ins}|=W-1,
  \label{eq:app_lbpec_first_order_patterns}
\end{equation}
where $g_1$ denotes the configuration with no Pauli insertions and
$\mathcal{S}_{\rm ins}$ indexes the selected nonidentity configurations.
With $N_{\rm tr}$ Clifford training circuits, direct acquisition of the
complete training set requires $N_{\rm tr}W$ noisy expectation values
measured on quantum hardware.
The value of $W$ is fixed by the chosen insertion ansatz and is not assumed to
equal the number of candidate noise parameters in the TENL model, where TENL
denotes target-equivalent noise learning. This repeated hardware acquisition
motivates learning a noise model with TENL and independently evaluating its
predictions before generating downstream training data classically.

\section{Proofs of the Target-Equivalence Theorem}
\label{app:equivalent_channel_proofs}

We prove parts~(i)--(iii) of
Theorem~\ref{thm:target_equivalence_consequences}.
Part~(i) follows from the exact decomposition of arbitrary-angle Pauli
rotation channels into Clifford-angle channels. Parts~(ii) and~(iii)
additionally use the diagonal action of Pauli noise on backward Pauli paths,
which allows target equivalence to determine the total path attenuation
without requiring equality of the layerwise noise parameters.

\subsection{Clifford-angle expansion}
Let
\begin{equation}
  \mathcal{R}_{P}(\theta)(\rho)
  =
  e^{-i\theta P/2}\rho e^{i\theta P/2}
  \label{eq:app_rotation_channel}
\end{equation}
be the channel associated with a Pauli rotation. Since
$P^2=I$, this channel can be written as
\begin{equation}
\begin{aligned}
  \mathcal{R}_{P}(\theta)
  =\;&
  a_0(\theta)\mathcal{R}_{P}(0)
  +a_1(\theta)\mathcal{R}_{P}(\pi/2) \\
  &+a_2(\theta)\mathcal{R}_{P}(\pi)
  +a_3(\theta)\mathcal{R}_{P}(3\pi/2),
\end{aligned}
\label{eq:app_clifford_angle_expansion}
\end{equation}
where, consistently with
Eq.~\eqref{eq:clifford_decomposition_coefficients},
\begin{equation}
\begin{aligned}
  a_0(\theta) &=
  \frac{|\cos\theta|}{2d(\theta)}+\frac{\cos\theta}{2}, &
  a_2(\theta) &=
  \frac{|\cos\theta|}{2d(\theta)}-\frac{\cos\theta}{2},\\
  a_1(\theta) &=
  \frac{|\sin\theta|}{2d(\theta)}+\frac{\sin\theta}{2}, &
  a_3(\theta) &=
  \frac{|\sin\theta|}{2d(\theta)}-\frac{\sin\theta}{2},
\end{aligned}
\label{eq:app_clifford_angle_coefficients}
\end{equation}
with $d(\theta)=|\sin\theta|+|\cos\theta|$. These coefficients satisfy
\begin{equation}
\begin{aligned}
  \sum_{s=0}^{3}a_s(\theta)&=1, &
  a_0(\theta)-a_2(\theta)&=\cos\theta, &
  a_1(\theta)-a_3(\theta)&=\sin\theta.
\end{aligned}
\label{eq:app_clifford_angle_coefficient_identities}
\end{equation}
Using $P^2=I$, direct expansion gives
\begin{equation}
  \mathcal{R}_{P}(\theta)(\rho)
  =
  \cos^2\!\left(\frac{\theta}{2}\right)\rho
  +
  \sin^2\!\left(\frac{\theta}{2}\right)P\rho P
  -
  \frac{i}{2}\sin\theta\,[P,\rho].
  \label{eq:app_rotation_channel_explicit}
\end{equation}
Substituting the channels at $0$, $\pi/2$, $\pi$, and $3\pi/2$ into the
right-hand side of Eq.~\eqref{eq:app_clifford_angle_expansion} and using
Eq.~\eqref{eq:app_clifford_angle_coefficient_identities} reproduces
Eq.~\eqref{eq:app_rotation_channel_explicit}, which proves the decomposition.
Composing
Eq.~\eqref{eq:app_clifford_angle_expansion}
with the fixed Clifford gates and layer maps gives, for any fixed collection of
linear maps $\{\mathcal{N}_l\}$,
\begin{equation}
\begin{aligned}
&\mathcal{N}_L\circ\mathcal{U}_L(\theta_L)
\circ\cdots\circ
\mathcal{N}_1\circ\mathcal{U}_1(\theta_1) \\
=\;&
\sum_{\bm{k}\in\{0,1,2,3\}^{L}}
\left[\prod_{l=1}^{L}a_{k_l}(\theta_l)\right]
\mathcal{N}_L\circ\mathcal{U}_L(k_L\pi/2)
\circ\cdots\circ
\mathcal{N}_1\circ\mathcal{U}_1(k_1\pi/2).
\end{aligned}
\label{eq:app_noisy_clifford_angle_expansion}
\end{equation}

\begin{proof}[Proof of part~(i) of
Theorem~\ref{thm:target_equivalence_consequences}]
Apply Eq.~\eqref{eq:app_noisy_clifford_angle_expansion} twice: once with
$\mathcal{N}_l=\mathcal{E}_l$ and once with
$\mathcal{N}_l=\mathcal{E}_l'$. For a Pauli observable $P\in\mathcal{S}_O$, the
expectation value under the SPL noise model $\{\mathcal{E}_l\}$ is
\begin{equation}
\begin{aligned}
&\tr{
P\,\mathcal{E}_L\circ\mathcal{U}_L(\theta_L)
\circ\cdots\circ
\mathcal{E}_1\circ\mathcal{U}_1(\theta_1)(\rho_{\rm in})
} \\
=\;&
\sum_{\bm{k}}
\left[\prod_{l=1}^{L}a_{k_l}(\theta_l)\right]
\tr{
P\,\mathcal{E}_L\circ\mathcal{U}_L(k_L\pi/2)
\circ\cdots\circ
\mathcal{E}_1\circ\mathcal{U}_1(k_1\pi/2)(\rho_{\rm in})
}.
\end{aligned}
\label{eq:app_true_noise_expansion}
\end{equation}
For each $\bm{k}$, the corresponding angle vector is a Clifford-angle vector.
By Eq.~\eqref{eq:equivalent_noise_condition}, every term in the sum is equal to
the same Clifford-angle expectation value computed with
$\{\mathcal{E}_l'\}$. Substituting these equal terms into
Eq.~\eqref{eq:app_true_noise_expansion} and using
Eq.~\eqref{eq:app_noisy_clifford_angle_expansion} again shows that
the two models give the same expectation value for every
$P\in\mathcal{S}_O$.
By linearity, this gives
Eq.~\eqref{eq:equivalent_noise_all_angles_observable} for
$O=\sum_{P\in\mathcal{S}_O}\alpha_P P$.
\end{proof}

\subsection{Noise rescaling on Clifford circuits}
We next record the rescaling rule used in the proofs of
parts~(ii) and~(iii) of
Theorem~\ref{thm:target_equivalence_consequences}. Fix a Clifford-angle circuit
and a Pauli observable $P\in\mathcal{S}_O$. Propagating $P$ backward through
the Clifford circuit produces a sequence of Pauli operators $Q_l$. An
elementary sparse Pauli--Lindblad (SPL) noise term with Pauli $P_{l,k}$ rescales
this Pauli path by $e^{-2\lambda_{l,k}}$ if
$\{Q_l,P_{l,k}\}=0$, and leaves it unchanged otherwise. Hence, for any gain
factor $G\geq0$,
\begin{equation}
\begin{aligned}
&\tr{
P\,\mathcal{E}_L^{(G)}\circ\mathcal{U}_L(\phi_L)
\circ\cdots\circ
\mathcal{E}_1^{(G)}\circ\mathcal{U}_1(\phi_1)(\rho_{\rm in})
} \\
=\;&
e^{
-2G
\sum_{l,k:\{Q_l,P_{l,k}\}=0}
\lambda_{l,k}
}
\tr{
P\,\mathcal{U}_L(\phi_L)\circ\cdots\circ
\mathcal{U}_1(\phi_1)(\rho_{\rm in})
}.
\end{aligned}
\label{eq:app_true_gain_rescaling}
\end{equation}
The same formula holds for the learned TENL model after replacing
$\lambda_{l,k}$ by $\hat{\lambda}_{l,k}$.

If Eq.~\eqref{eq:equivalent_noise_condition} holds, then for every Clifford
angle vector and Pauli observable, the total path-rescaling factors of the
SPL noise model and the learned TENL model agree whenever the ideal Clifford
expectation value is nonzero:
\begin{equation}
  e^{
  -2\sum_{l,k:\{Q_l,P_{l,k}\}=0}\lambda_{l,k}
  }
  =
  e^{
  -2\sum_{l,k:\{Q_l,P_{l,k}\}=0}\hat{\lambda}_{l,k}
  }.
  \label{eq:app_equivalent_rescaling_factor}
\end{equation}
If the ideal Clifford expectation value is zero, every layerwise SPL Pauli map
only rescales the same backward Pauli path and therefore preserves the zero
response. Hence the responses generated by
$\mathcal{E}_l^{\prime(G-1)}\circ\mathcal{E}_l$,
$\mathcal{E}_l^{\prime(G)}$, and, whenever the inverse exists,
$(\mathcal{E}_l')^{-1}\circ\mathcal{E}_l$ are all zero. Parts~(ii) and~(iii)
therefore hold trivially in this case.

\begin{proof}[Proof of part~(ii) of
Theorem~\ref{thm:target_equivalence_consequences}]
It suffices to prove the identity for each Pauli
$P\in\mathcal{S}_O$ and each Clifford-angle circuit, because
Eq.~\eqref{eq:app_noisy_clifford_angle_expansion} then extends the result to
arbitrary $\bm{\theta}$ and linearity extends it to
$O=\sum_{P\in\mathcal{S}_O}\alpha_P P$.

For a fixed Clifford-angle circuit, the left-hand side of
Eq.~\eqref{eq:lcqem_zne_identity} contains the SPL noise
$\{\mathcal{E}_l\}$ at gain $1$ and the additional noise from the learned TENL
model at gain $G-1$. Its rescaling factor along the Pauli path is therefore
\begin{equation}
  e^{
  -2\sum_{l,k:\{Q_l,P_{l,k}\}=0}\lambda_{l,k}
  }
  e^{
  -2(G-1)\sum_{l,k:\{Q_l,P_{l,k}\}=0}\hat{\lambda}_{l,k}
  }.
  \label{eq:app_zne_lhs_factor}
\end{equation}
By Eq.~\eqref{eq:app_equivalent_rescaling_factor}, this factor equals
\begin{equation}
  e^{
  -2G\sum_{l,k:\{Q_l,P_{l,k}\}=0}\hat{\lambda}_{l,k}
  },
  \label{eq:app_zne_rhs_factor}
\end{equation}
which is exactly the rescaling factor of the learned TENL model at noise gain
$G$. Thus Eq.~\eqref{eq:lcqem_zne_identity} holds for each Clifford-angle
circuit and Pauli observable. Since both
$\mathcal{E}_l^{\prime(G-1)}\circ\mathcal{E}_l$ and
$\mathcal{E}_l^{\prime(G)}$ are angle-independent layer maps,
Eq.~\eqref{eq:app_noisy_clifford_angle_expansion} extends this identity to
arbitrary $\bm{\theta}$, and linearity extends it to the full observable $O$.
\end{proof}

\begin{proof}[Proof of part~(iii) of
Theorem~\ref{thm:target_equivalence_consequences}]
As in the previous proof, it is enough to consider a Clifford-angle circuit and
a Pauli observable $P\in\mathcal{S}_O$. The SPL noise channel $\mathcal{E}_l$
contributes the factor
\begin{equation}
  e^{
  -2\sum_{l,k:\{Q_l,P_{l,k}\}=0}\lambda_{l,k}
  }.
  \label{eq:app_pec_true_factor}
\end{equation}
By the invertibility assumption in part~(iii), each elementary Pauli channel
in the learned TENL model has a well-defined inverse.
The inverse of the learned elementary channel rescales an anticommuting Pauli
path by $e^{2\hat{\lambda}_{l,k}}$. Therefore, inserting
$(\mathcal{E}_l')^{-1}$ after the SPL noise channel $\mathcal{E}_l$ contributes
the additional factor
\begin{equation}
  e^{
  2\sum_{l,k:\{Q_l,P_{l,k}\}=0}\hat{\lambda}_{l,k}
  }.
  \label{eq:app_pec_inverse_factor}
\end{equation}
Multiplying Eqs.~\eqref{eq:app_pec_true_factor} and
\eqref{eq:app_pec_inverse_factor}, and using
Eq.~\eqref{eq:app_equivalent_rescaling_factor}, gives a total factor equal to
$1$. Hence the expectation value after applying the inverse channels of the
learned TENL model is the noiseless Clifford-circuit expectation value.
Finally, because
$(\mathcal{E}_l')^{-1}\circ\mathcal{E}_l$ and the identity channel are
angle-independent layer maps, applying
Eq.~\eqref{eq:app_noisy_clifford_angle_expansion} with
$\mathcal{N}_l=(\mathcal{E}_l')^{-1}\circ\mathcal{E}_l$ on the noisy side and
$\mathcal{N}_l=\mathcal{I}$ on the noiseless side extends the identity to
arbitrary $\bm{\theta}$. Linearity over
$O=\sum_{P\in\mathcal{S}_O}\alpha_P P$ then gives
Eq.~\eqref{eq:lcqem_pec_identity}.
\end{proof}

\section{Details of PEC and LBPEC Comparisons}
\label{app:pec_lbpec_details}

This appendix gives the detailed comparison supporting the standard-PEC and
LBPEC analyses in Sec.~\ref{sec:resource_advantages}. We
first compare the quasiprobability $\ell_1$ norm of PEC based on the synthetic
SPL noise model and on the learned TENL model. We then give the LBPEC
resource comparison used in the main text.

\subsection{PEC overheads of the synthetic SPL noise model and the learned
TENL model}
\label{app:lcqem_pec_vs_pec}

PEC based on the synthetic SPL noise model inverts all of its modeled
components, whereas PEC based on the learned TENL model inverts the learned
representation. Since the nominal PEC sampling overhead for
the factorized construction used here is proportional to the square of its
quasiprobability $\ell_1$ norm, omitting components established to be irrelevant to the
target expectation value can reduce this resource factor.

For an elementary Pauli channel
\begin{equation}
  \mathcal{E}_{l,k}(\rho)
  =
  \omega_{l,k}\rho+(1-\omega_{l,k})P_{l,k}\rho P_{l,k},
  \qquad \omega_{l,k}>\frac{1}{2},
  \label{eq:app_compare_elementary_channel}
\end{equation}
the $\ell_1$ norm of the inverse decomposition is
\begin{equation}
  \gamma_{l,k}^{\rm PEC}
  =
  \frac{1}{2\omega_{l,k}-1}.
  \label{eq:app_compare_single_norm}
\end{equation}
For the factorized inverse decomposition, the corresponding $\ell_1$ norm is
the product, over all inverted elementary channels, of the single-term norms
$\gamma_{l,k}^{\rm PEC}$ defined in
Eq.~\eqref{eq:app_compare_single_norm}.
Substituting $2\omega_{l,k}-1=e^{-2\lambda_{l,k}}$ into this product gives the
total norm
\begin{equation}
  \Gamma(\mathcal{M})
  =
  \prod_{l,k}\frac{1}{1-2p_{l,k}}
  =
  \exp{2\sum_{l,k}\lambda_{l,k}},
  \qquad p_{l,k}=1-\omega_{l,k}<\frac{1}{2},
  \label{eq:app_pec_factorized_norm}
\end{equation}
and the nominal sampling-overhead factor is $\Gamma(\mathcal{M})^2$.

We evaluate this diagnostic for the two simulator-only configurations reported
in the standard-PEC analysis of Sec.~\ref{sec:resource_advantages}: an open
$1\times6$ chain with $N=4$
and an open $3\times3$ lattice with $N=3$. Both use the Trotterized Ising
circuit and synthetic SPL noise model of
Sec.~\ref{sec:results_large_scale_validation}, with
$\theta_h=\theta_J=-2$ and $\gamma=4\times10^{-3}$. At each native
controlled-$Z$ occurrence, the active weight-one and weight-two Pauli
components have error probabilities $\gamma$ and $\gamma/10$, respectively.
Because each $R_{ZZ}$ interaction is compiled into two controlled-$Z$ gates,
the two circuits contain $40$ and $72$ native controlled-$Z$ occurrences.
Under the composite-layer representation of
Eq.~\eqref{eq:results_general_pqc}, they contain $29$ and $40$ fitted noise
locations, respectively.

For each local-$Z_i$ observable, we generate $64$ base Clifford settings by
sampling the parameterized angles from $\{0,\pi/2\}$ and applying the
deterministic $\pi/2$ repair required to obtain a nonzero ideal stabilizer
expectation value. Each accepted base circuit is then paired with every
local-$Z_j$ observable having a nonzero ideal expectation value. The
corresponding noisy expectation values are evaluated deterministically using
the SPD procedure described in Appendix~\ref{app:spd_details}.
Circuit--Pauli pairs with $|f_m|<0.16$ are discarded before the logarithmic
fit; all expanded pairs pass this cutoff, yielding $838$ and $1446$ retained
learning-matrix rows. We fit the full weight-at-most-two candidate dictionary
at every noise location using ordinary unweighted NNLS. The resulting matrix
dimensions and ranks are reported in
Table~\ref{tab:app_pec_noise_compare}.

The table compares the factorized inverse norms of the synthetic SPL noise
model and the learned TENL model. Its last column reports
\begin{equation}
  \epsilon_2
  =\left\|
  \bm z_{\rm syn}^{(2)}-\bm z_{\rm TENL}^{(2)}
  \right\|_2,
  \label{eq:app_pec_response_diagnostic}
\end{equation}
where the vectors contain the deterministic SPD predictions of all local
$Z_i$ expectation values after replacing every $p_{l,k}$ by $2p_{l,k}$.
All noisy training expectation values, inverse norms, and doubled-noise
diagnostics are deterministic simulator quantities; no finite-shot or Monte
Carlo PEC samples are drawn.

\begin{table*}[t]
  \centering
  \begingroup
  \small
  \setlength{\tabcolsep}{5.5pt}
  \caption{
  Numerical sampling-overhead diagnostic for probabilistic error cancellation
  (PEC) using the synthetic SPL noise model and the model learned by
  target-equivalent noise learning (TENL). $L_{\rm n}$ is the
  number of fitted noise locations; the rank of the learning matrix is
  shown in parentheses after its dimensions. The overhead-reduction column is
  $\Gamma_{\rm syn}^{2}/\Gamma_{\rm TENL}^{2}$. All entries are deterministic
  simulator results for a single fixed training-set realization and contain no
  quantum-hardware data or Monte Carlo PEC sampling.
  }
  \label{tab:app_pec_noise_compare}
  \begin{tabular}{lccccccc}
    \toprule
    Geometry & $(n,N)$ & $L_{\rm n}$ & $\dim(M)$ (rank)
    & $\Gamma_{\rm syn}$ & $\Gamma_{\rm TENL}$
    & Overhead reduction & $\epsilon_2$ \\
    \midrule
    Open $1\times6$ chain & $(6,4)$ & $29$ & $838\times4437\;(221)$
    & $9.1691$ & $5.7566$ & $2.537$ & $1.248\times10^{-3}$ \\
    Open $3\times3$ lattice & $(9,3)$ & $40$ & $1446\times14040\;(412)$
    & $53.9742$ & $18.0004$ & $8.991$ & $3.055\times10^{-3}$ \\
    \bottomrule
  \end{tabular}
  \endgroup
\end{table*}

For the two fitted solutions, the exact factorized inverse norms are smaller
than those of the corresponding synthetic SPL noise models, while the
corresponding local-$Z_i$ expectation-vector discrepancies $\epsilon_2$ remain
small. In particular, the rank deficiencies
in Table~\ref{tab:app_pec_noise_compare} mean that the retained learning-matrix
rows do not uniquely identify all candidate rates. The reported norms therefore
belong to the particular unweighted NNLS solutions rather than to the
minimum-norm nonnegative models reproducing the training data.

\subsection{\texorpdfstring{$k=1$}{k=1} significant-error LBPEC setting}
\label{app:first_order_lbpec_setting}

In the comparison below, LBPEC denotes the $k=1$ significant-error ansatz of
Ref.~\cite{strikisLearningBasedQuantumError2021}, as described in
Appendix~\ref{app:qem_background_details}. We instantiate this ansatz using the configuration set in
Eq.~\eqref{eq:app_lbpec_first_order_patterns} with $k=1$, consisting of
the identity pattern and selected single-location Pauli insertions,
for a total of $W$ configurations. Here, $k=1$ restricts each retained nonidentity configuration
to one eligible two-qubit-gate location.
With $N_{\rm tr}$ Clifford training circuits for the fixed observable, and
hence $N_{\rm tr}$ training instances, direct acquisition requires
$N_{\rm tr}W$ noisy expectation values measured on quantum hardware. In the
model-reuse scaling setting of Sec.~\ref{sec:resource_advantages}, $N_{\rm tr}$,
$W$, and the hardware expectation-value count for TENL and independent model
validation each grow
linearly with the number of eligible two-qubit-gate locations. The resulting
quadratic-to-linear reduction in hardware expectation-value count is described
in the model-reuse analysis of Sec.~\ref{sec:resource_advantages}.

\subsection{Circuit-growth condition for the LBPEC comparison}
\label{app:lbpec_growth_condition}

The LBPEC comparison concerns circuit families in which the target observable
spreads into many high-weight Pauli paths under Heisenberg evolution. This is
the regime in which classical Pauli-path simulation becomes costly and in
which the $k=1$ LBPEC ansatz considered here can miss relevant error
contributions.

\begin{assumption}
\label{assumption:app_lbpec_growth}
Consider an observable $O=\sum_{P\in\mathcal{S}_O}\alpha_P P$ with
$|\mathcal{S}_O|=\mathrm{poly}(n)$. There exist a Pauli term
$P\in\mathcal{S}_O$ and a layer index $l$ such that
\begin{equation}
  U_{l+1}^\dagger\cdots U_L^\dagger P U_L\cdots U_{l+1}
  =
  \sum_{i\in\mathcal{I}_l}\alpha_i P_i ,
  \label{eq:app_pauli_spreading}
\end{equation}
where the number of terms $P_i$ that can contribute nonzero expectation values
after the first $l$ layers is $\Omega(2^n)$, and at least one such $P_i$ has
Pauli weight $\Omega(n)$.
\end{assumption}

This assumption is a diagnostic for a hard Pauli-path regime. If the number of
Pauli paths stayed polynomial for all layers, or if all relevant Pauli paths had
weight only $\mathcal{O}(\log n)$, then the corresponding expectation values
could be estimated by Pauli-path methods in polynomial or quasipolynomial time.

We invoke two elementary consequences of the Clifford-angle expansion in
Appendix~\ref{app:equivalent_channel_proofs} because they map the hard Pauli
paths in Assumption~\ref{assumption:app_lbpec_growth} to classically simulable
Clifford-angle probes.

\begin{lemma}
\label{lem:app_nonzero_to_clifford}
Let $P$ be a Pauli observable and let $U(\bm{\theta})$ be a parameterized
circuit of the form in Eq.~\eqref{eq:results_general_pqc}, with
input state $\rho_{\rm in}=\ket{0}\!\bra{0}^{\otimes n}$. If there exists
$\bm{\theta}\in[0,2\pi)^L$ such that
\begin{equation}
  \Tr{P\,U(\bm{\theta})\rho_{\rm in}U(\bm{\theta})^\dagger}\neq0,
  \label{eq:app_nonzero_expectation}
\end{equation}
then there exists a Clifford-angle vector
$\tilde{\bm{\theta}}\in\{0,\pi/2,\pi,3\pi/2\}^{L}$ such that
\begin{equation}
  \Tr{
  P\,U(\tilde{\bm{\theta}})\rho_{\rm in}
  U(\tilde{\bm{\theta}})^\dagger
  }
  =\pm1 .
  \label{eq:app_nonzero_to_clifford}
\end{equation}
\end{lemma}

\begin{proof}
By the Clifford-angle expansion, the expectation value in
Eq.~\eqref{eq:app_nonzero_expectation} is a linear combination of expectation
values obtained from Clifford-angle circuits with the same gate configuration.
If the linear combination is nonzero, at least one Clifford-angle expectation
value is nonzero. Since a Clifford circuit maps a Pauli observable to a Pauli
observable and $\rho_{\rm in}=\ket{0}\!\bra{0}^{\otimes n}$ is a stabilizer
state, such a Pauli expectation value can only be $-1$, $0$, or $1$. Therefore
one Clifford-angle circuit gives an expectation value of $\pm1$.
\end{proof}

\begin{lemma}
\label{lem:app_pauli_path_to_clifford}
Let $P$ be a Pauli observable and suppose that
\begin{equation}
  U(\bm{\theta})^\dagger P U(\bm{\theta})
  =
  \sum_i \alpha_i P_i .
  \label{eq:app_pauli_path_expansion}
\end{equation}
For every term with $\alpha_i\neq0$, there exists a Clifford-angle vector
$\tilde{\bm{\theta}}\in\{0,\pi/2,\pi,3\pi/2\}^{L}$ such that
\begin{equation}
  U(\tilde{\bm{\theta}})^\dagger P U(\tilde{\bm{\theta}})
  =
  \pm P_i .
  \label{eq:app_pauli_path_to_clifford}
\end{equation}
\end{lemma}

\begin{proof}
Apply the Clifford-angle expansion in the Heisenberg picture. The operator
$U(\bm{\theta})^\dagger P U(\bm{\theta})$ is a linear combination of operators
$U(\tilde{\bm{\theta}})^\dagger P U(\tilde{\bm{\theta}})$ over Clifford-angle
vectors $\tilde{\bm{\theta}}$. Each such operator is a Pauli operator up to a
sign. Since Pauli operators form an orthogonal operator basis, any Pauli term
$P_i$ with nonzero coefficient in Eq.~\eqref{eq:app_pauli_path_expansion} must
appear, up to sign, in at least one Clifford-angle term.
\end{proof}

Combining Lemmas~\ref{lem:app_nonzero_to_clifford} and
\ref{lem:app_pauli_path_to_clifford}, for each relevant Pauli path
$P_i$ in Assumption~\ref{assumption:app_lbpec_growth} one can choose
Clifford-angle circuits for the two circuit blocks
\begin{equation}
  V_1=U_l\cdots U_1,\qquad
  V_2=U_L\cdots U_{l+1},
  \label{eq:app_v1_v2_blocks}
\end{equation}
such that $V_2^\dagger P V_2=\pm P_i$ and
$\Tr{\rho_{\rm in}V_1^\dagger P_i V_1}=\pm1$. These Clifford configurations
are the hard instances used in the LBPEC lower-bound arguments below.

\begin{figure*}[htbp!]
  \centering
  \begin{subfigure}{0.48\textwidth}
    \centering
    \includegraphics[width=\linewidth]{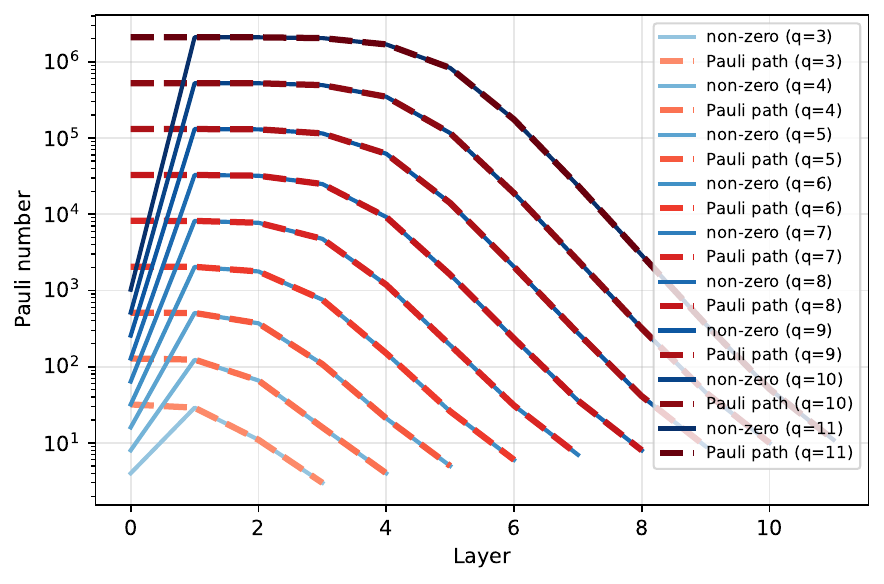}
    \caption{}
    \label{fig:app_pauli_path_number}
  \end{subfigure}
  \begin{subfigure}{0.48\textwidth}
    \centering
    \includegraphics[width=\linewidth]{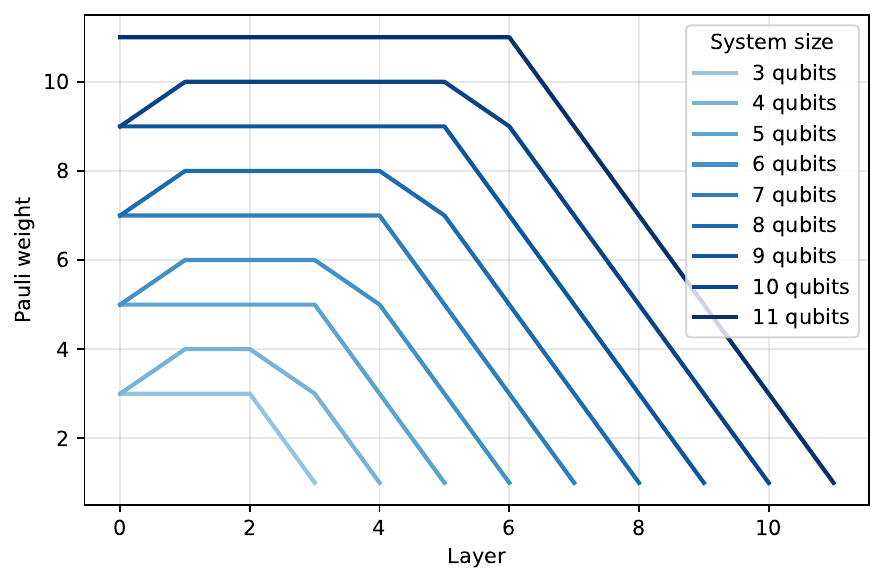}
    \caption{}
    \label{fig:app_pauli_path_weight}
  \end{subfigure}
  \caption{
  \justifying
  Pauli-path complexity for one-dimensional Trotterized Ising circuits with
  qubit number $n=3,\ldots,11$ and Trotter step number $N=n$.
  (a) Number of Pauli paths as a function of the layer index.
  (b) Maximum Pauli weight along the Pauli paths. These diagnostics document
  the finite-size instances used in the comparison.
  }
  \label{fig:app_pauli_path_complexity}
\end{figure*}

Figure~\ref{fig:app_pauli_path_complexity} illustrates the corresponding finite-size behavior for the
Trotterized Ising circuits used in the comparison. For one-dimensional circuits
with $n=3,\ldots,11$, topology $1\times n$, Trotter step number $N=n$, and
$\theta_h=\theta_J=N\pi/4$, the Pauli-path number grows rapidly with $n$, and
the maximum Pauli weight reaches the system size.

\subsection{Constant error-rate regime}
\label{app:lbpec_constant_error_rate}

We first consider a simplified noise model that already captures the relevant
obstruction for Pauli-insertion LBPEC. A single layer of local depolarizing noise
\begin{equation}
  \mathcal{E}=\mathcal{E}_{\rm D}^{\otimes n},
  \qquad
  \mathcal{E}_{\rm D}(\rho)
  =
  \gamma\,\Tr{\rho}\frac{I}{2}+(1-\gamma)\rho,
  \label{eq:app_local_depolarizing}
\end{equation}
is inserted between the two circuit blocks $V_1$ and $V_2$ in
Eq.~\eqref{eq:app_v1_v2_blocks}. In the constant error-rate
regime, $\gamma=\Theta(1)$.

For the Pauli term $P$ identified in
Assumption~\ref{assumption:app_lbpec_growth}, one can choose a
Clifford-angle configuration
in which $P$ has noiseless expectation value $\pm1$ and propagates back
to $\pm P_i$ at the noise layer. The Pauli weight of $P_i$ scales linearly
with the number of qubits. The noisy expectation value then acquires
the depolarizing factor
\begin{equation}
  r_{\mathcal{E}}(P_i)
  =
  (1-\gamma)^{|P_i|}
  =
  (1-\gamma)^{\Theta(n)}.
  \label{eq:app_depolarizing_factor}
\end{equation}
Suppose LBPEC uses Pauli insertion channels
$\{\mathcal{Q}_k\}_{k=1}^{K}$ with coefficients $\{\beta_k\}_{k=1}^{K}$. For
the hard Clifford configurations above, each inserted noisy expectation value
is still multiplied by the same exponentially small factor
$(1-\gamma)^{\Theta(n)}$, up to a sign determined by the commutation relation
between $\mathcal{Q}_k$ and $P_i$. Therefore the worst-case error obeys
\begin{equation}
  \epsilon_{\rm LBPEC}^{\rm wc}
  \ge
  1-\sum_{k=1}^{K}|\beta_k|(1-\gamma)^{\Theta(n)}.
  \label{eq:app_lbpec_constant_lower_bound}
\end{equation}
Consequently, reducing the worst-case error below a constant requires
\begin{equation}
  \sum_{k=1}^{K}|\beta_k|
  =\exp{\Omega(n)},
  \label{eq:app_lbpec_exponential_norm}
\end{equation}
where the hidden constant depends on the linear Pauli-weight fraction in the
hard path. This leads to exponential sampling overhead. For the one-qubit
channel in Eq.~\eqref{eq:app_local_depolarizing}, the exact quasiprobability
$\ell_1$ norm of the inverse is
\begin{equation}
  \Gamma_1=\frac{2+\gamma}{2(1-\gamma)}.
  \label{eq:app_depolarizing_inverse_norm}
\end{equation}
The tensor-product inverse therefore has norm $\Gamma_1^n$ and sampling
overhead $\Gamma_1^{2n}=\exp{\Theta(n)}$ at fixed $\gamma$. Thus, in the
constant error-rate regime, both inverse-channel sampling and a uniformly
accurate Pauli-insertion LBPEC estimator can have exponential mitigation
overhead.

\subsection{Vanishing error-rate regime}
\label{app:lbpec_vanishing_error_rate}

We next consider the regime in which the total accumulated noise remains
bounded, for example $\gamma=\mathcal{O}(1/n)$ for the local depolarizing model
in Eq.~\eqref{eq:app_local_depolarizing}. In this regime the tensor-product
PEC overhead $\Gamma_1^{2n}$ associated with inversion of the tensor-product
TENL model remains $\mathcal{O}(1)$.
We evaluate the fitting residual of the tested first-order LBPEC scheme in
this regime.

For a Pauli operator $Q$, define $r_{\mathcal{E}}(Q)$ by
\begin{equation}
  \mathcal{E}(Q)=r_{\mathcal{E}}(Q)Q .
  \label{eq:app_noise_eigenvalue}
\end{equation}
For local depolarizing noise,
$r_{\mathcal{E}}(Q)=(1-\gamma)^{|Q|}$. For a Pauli insertion $Q_k$, define
\begin{equation}
  s_{i,k}
  =
  \begin{cases}
  1, & [P_i,Q_k]=0,\\
  -1, & \{P_i,Q_k\}=0 .
  \end{cases}
  \label{eq:app_commutation_sign}
\end{equation}
For the hard Clifford configurations indexed by $i$, the fitting problem within
the chosen $k=1$ LBPEC insertion set reduces to approximating the all-ones
vector by the columns $r_{\mathcal{E}}(P_i)s_{i,k}$. Thus the best achievable
worst-case bias within this insertion set and over the selected hard instances
is lower bounded by
\begin{equation}
  \min_{\bm{\beta}}
  \max_{i\in\mathcal{I}}
  \left|
  1-\sum_{k}\beta_k r_{\mathcal{E}}(P_i)s_{i,k}
  \right|.
  \label{eq:app_lbpec_minmax}
\end{equation}
Equivalently, if $b$ is the all-ones vector, $D$ is the diagonal matrix with
$D_{ii}=r_{\mathcal{E}}(P_i)$, and $A_{ik}=s_{i,k}$, this quantity is
\begin{equation}
  \min_{\bm{\beta}}\|DA\bm{\beta}-b\|_{\infty}.
  \label{eq:app_lbpec_linear_program}
\end{equation}
This is a linear program after introducing an auxiliary variable for the
$\ell_\infty$ norm.

\begin{figure}[htbp!]
  \centering
  \includegraphics[width=0.45\columnwidth]{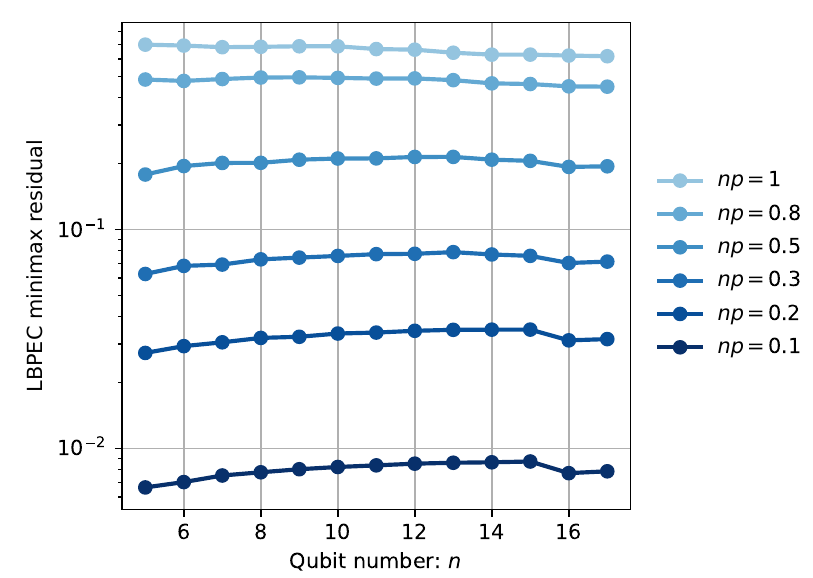}
  \caption{
  \justifying
  Numerical lower bound on the worst-case fitting error over the retained
  Pauli terms for the tested first-order LBPEC scheme on open Ising chains with
  $n=5,\ldots,17$ qubits and $N=n$ Trotter steps.
  Each point is obtained by fitting the retained Pauli terms using the
  identity and all $3n$ single-qubit Pauli insertions at the noise layer.
  Each curve has a fixed value of $np$, where $p$ is the error probability
  of each elementary Pauli channel.
  }
  \label{fig:app_lbpec_worst_case}
\end{figure}

For the numerical comparison, we place the noise layer after the first
$R_{ZZ}$ layer and the subsequent $R_X$ layer. We propagate the local
observables $Z_1,\ldots,Z_n$ backward together and use the retained Pauli
terms as the rows of Eq.~\eqref{eq:app_lbpec_linear_program}. Each of the
three independent elementary Pauli channels has error probability $p$,
so the depolarizing parameter is $\gamma=1-(1-2p)^2=4p(1-p)$.
At each of the six values of $np$, the minimax residual is nonzero at
every circuit size tested (Fig.~\ref{fig:app_lbpec_worst_case}).

\section{Hardware Experiment Details}
\label{app:hardware_details}

The hardware experiments use the same connected 9-qubit subgraph selected
from the 13-qubit superconducting quantum processor described in
Sec.~\ref{sec:results_hardware_zne}. The physical qubit labels are
non-consecutive because they follow the native device labeling. The Ising
interaction graph is chosen to match this connected subgraph, and the
$R_{ZZ}$ interactions are scheduled into three disjoint parallel patterns, as
shown in Fig.~\ref{fig:hardware_circuit}. This scheduling respects the device
connectivity and allows all two-qubit gates within the same pattern to be
executed in parallel.

All target circuits are compiled into the native gate set of the device. The
single-qubit transverse-field rotations are implemented through
\begin{equation}
  R_X(\theta)=H R_Z(\theta) H .
  \label{eq:app_hardware_rx_compile}
\end{equation}
The two-qubit interaction $R_{ZZ}(\theta)$ is compiled using Hadamard gates,
native controlled-$Z$ gates, and $R_Z$ rotations. In the noise-learning stage,
adjacent Clifford gates in the compiled circuit are grouped into Clifford
layers. Each noisy Clifford layer is modeled as an ideal Clifford layer followed
by an effective SPL noise channel.

The Clifford training circuits have the same compiled gate configuration as the
target Trotter circuits. They differ only in that the rotation angles of the
$R_Z$ gates are restricted to
$\{0,\pi/2,\pi,3\pi/2\}$, so that the resulting circuits are Clifford circuits.
Before hardware execution, the candidate Clifford training set is screened to
reduce linear dependence in the TENL regression matrix. The noisy Clifford
expectation values are obtained from Pauli-twirled circuit executions and then
processed with readout-error mitigation (REM) before solving the TENL fitting
problem.
For supplementary shot accounting, fitting one TENL model uses
$40$ Clifford training circuits. Each circuit is evaluated using
$512$ independently sampled Pauli-twirled realizations, with $32$ measurement
shots per realization. Thus, one noisy Clifford expectation value contains
$16{,}384$ recorded outcomes, and fitting one TENL model therefore uses
$655{,}360$ outcomes in total.

For each physical qubit $i$, we calibrate the local readout channel by preparing
the computational-basis states and estimating the conditional probabilities
\begin{equation}
  A_i(y|x)=\Pr(\text{measured }y\mid \text{prepared }x),
  \qquad x,y\in\{0,1\}.
\end{equation}
Let
\begin{equation}
  \bm q_i=
  \begin{pmatrix}
    q_i(0)\\ q_i(1)
  \end{pmatrix}
\end{equation}
be the observed single-qubit outcome distribution for qubit $i$ in an
experiment. The local readout-error-mitigated distribution is
\begin{equation}
  \widehat{\bm p}_i=A_i^{-1}\bm q_i .
  \label{eq:local_readout_decoder_distribution}
\end{equation}
Therefore the observable-level decoder for a single-qubit $Z_i$ expectation
value is
\begin{equation}
  \widehat{\langle Z_i\rangle}_{\rm REM}
  =
  \begin{pmatrix}1&-1\end{pmatrix}
  A_i^{-1}\bm q_i .
  \label{eq:local_readout_decoder_z}
\end{equation}
The local REM magnetization estimator is
\begin{equation}
  \widehat{\langle M_Z\rangle}_{\rm REM}
  =
  \frac{1}{n}\sum_{i=1}^{n}
  \widehat{\langle Z_i\rangle}_{\rm REM}.
  \label{eq:local_readout_decoder_mz}
\end{equation}

\begin{figure}[htbp!]
  \centering
  \begin{subfigure}{0.48\columnwidth}
    \centering
    \includegraphics[width=\linewidth]{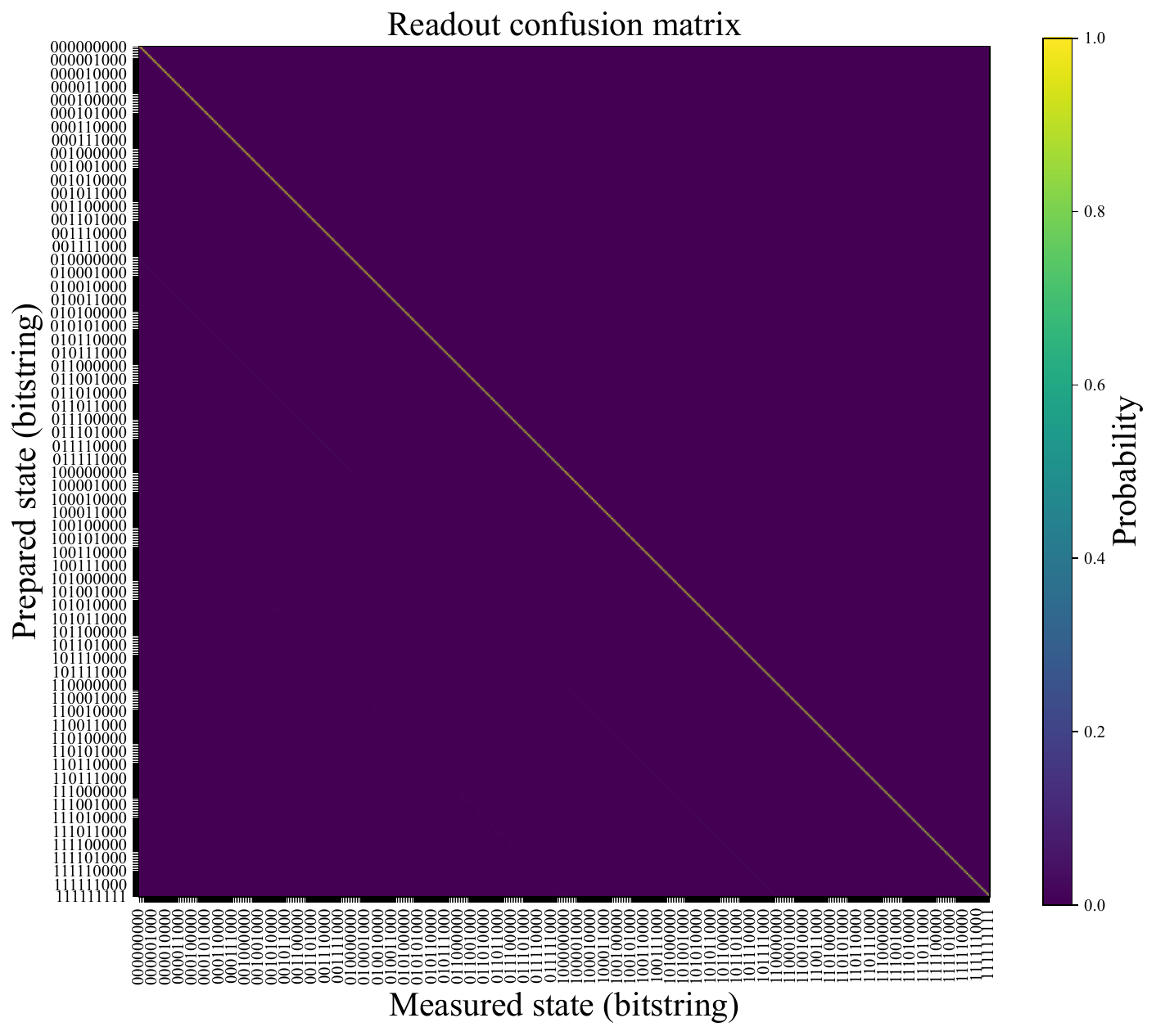}
    \caption{}
    \label{fig:readout_global}
  \end{subfigure}
  \begin{subfigure}{0.48\columnwidth}
    \centering
    \includegraphics[width=\linewidth]{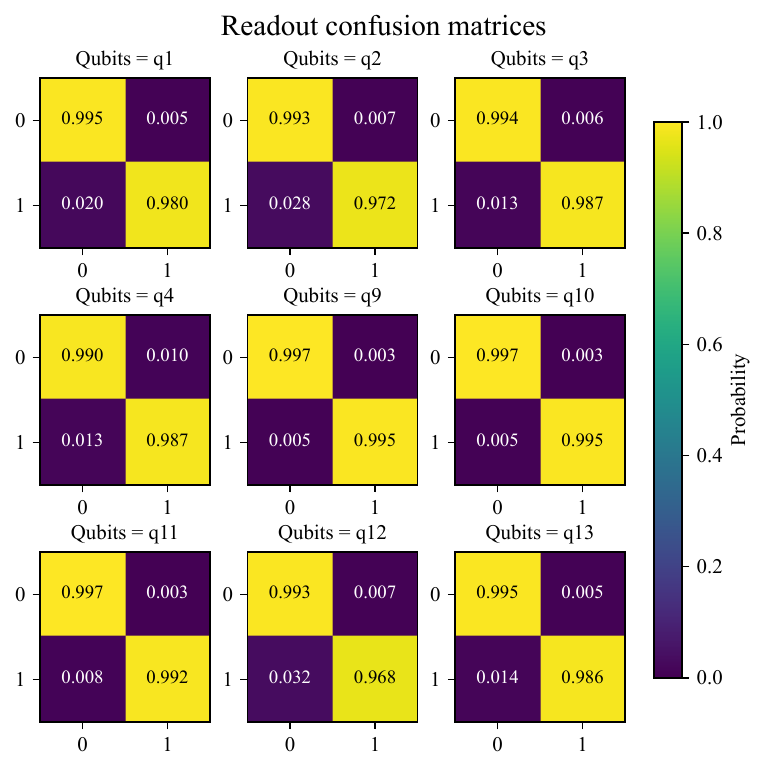}
    \caption{}
    \label{fig:readout_local}
  \end{subfigure}
  \caption{
  \justifying
  Readout calibration for the selected 9-qubit device subgraph.
  (a) Global $2^9\times2^9$ confusion matrix.
  (b) Single-qubit calibration matrices used by the local
  observable-level decoder for the magnetization.
  }
  \label{fig:readout_mitigation}
\end{figure}

For the main $N=2$--$5$ analysis, the hardware noise-gain dependence is fitted
with the six ans\"atze described in
Sec.~\ref{sec:methods_hardware_readout}. The Exp1 estimates are used in the
main analysis, and the remaining families are fit-form sensitivity checks.
Each noise-gain point in the hardware ZNE data uses
\begin{equation}
  12\times1024\times32=393{,}216
  \label{eq:app_hardware_shots_per_point}
\end{equation}
measurement shots: $12$ independent repeats, $1024$ randomized Pauli-inserted
and Pauli-twirled circuit realizations per repeat, and $32$ shots per
realization. The seven noise-gain points therefore require $2{,}752{,}512$
target-circuit shots for each fixed value of $N$.

\paragraph{Uncertainty estimation for the sequential two-stage extrapolation.}
At each noise-gain point, the $12$ repeat-level estimates are summarized by their
mean and standard error of the mean. The uncertainty of each first-stage
fixed-$N$ zero-noise estimate is obtained from $1000$ parametric resamples of
these summaries, with the corresponding noise-gain model refitted for every resample
\cite{efronIntroductionBootstrap1993}.

For the second-stage ordinary unweighted fit with $x_N=1/N$, let
$X_{N,k}=x_N^{2k}$, $B=(X^{\mathsf T}X)^{-1}X^{\mathsf T}$, and
$\Sigma=\operatorname{diag}(\sigma_N^2)$, where $\sigma_N$ is the reported
first-stage standard uncertainty. Under the assumption of independence across $N$, the
propagated covariance is
\begin{equation}
  \operatorname{Cov}(\widehat{\bm a})=B\Sigma B^{\mathsf T}.
  \label{eq:app_hardware_stage_two_covariance}
\end{equation}

The additional $N=10$ depth test uses the same seven-noise-gain acquisition but a
separate fitting window: the displayed fits use the four smallest noise-gain factors,
$G\in\{1,1.2,1.4,1.6\}$, while the three higher-noise-gain points are shown but
excluded from the fits.

\begin{figure*}[t]
  \centering
  \includegraphics[width=0.98\textwidth]{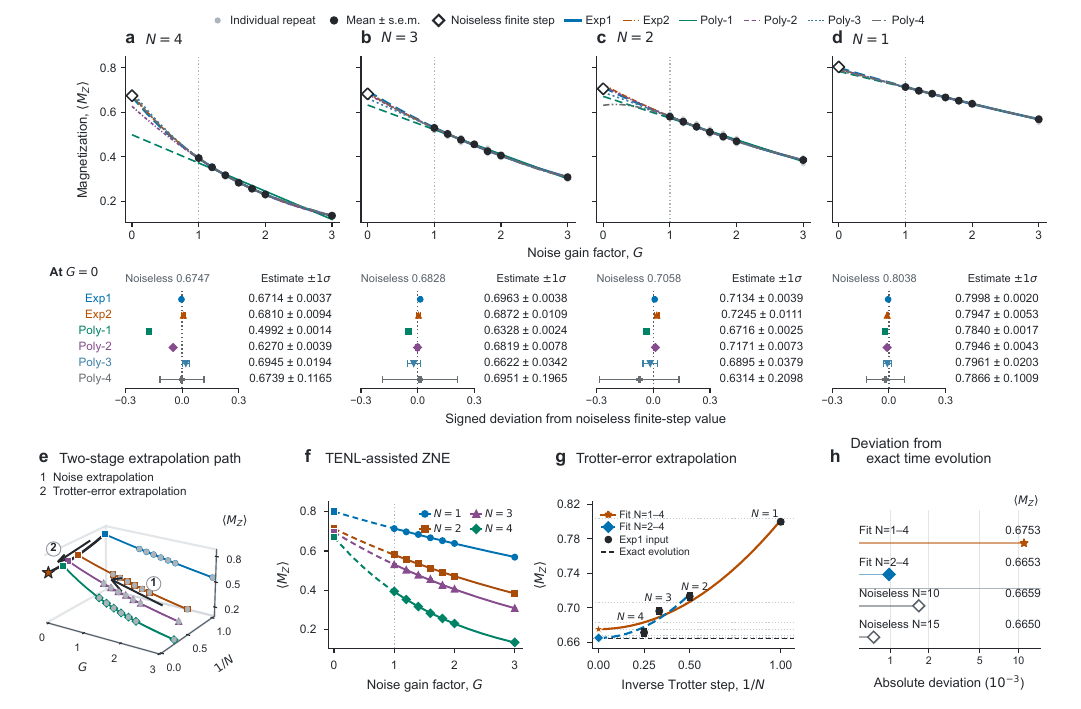}
  \caption{
  \justifying
  Additional sequential two-stage extrapolation of hardware noise and finite-step
  Trotter error for $\theta_h=\theta_J=-1$. (a)--(d) Zero-noise extrapolation
  (ZNE) assisted by target-equivalent noise learning (TENL) for
  Trotter step numbers $N=4,3,2,1$. Gray points show the 12 independent
  repeat-level hardware expectation-value estimates after global readout-error mitigation at each noise gain, black
  markers show the mean $\pm$ standard error of the mean (s.e.m.),
  and colored curves show the four polynomial fits (Poly-1--Poly-4), the
  single-exponential fit (Exp1), and the quadratic-exponent fit (Exp2). Open
  diamonds mark independent noiseless finite-$N$ references.
  The plots below (a)--(d) show the signed deviations of the six zero-noise
  estimates at $G=0$ from the corresponding noiseless finite-$N$ values.
  Error bars denote $1\sigma$ uncertainties from $1000$ parametric resamples.
  (e) Sequence of the two extrapolations:
  first $G\to0$ independently at fixed $N$, followed by $1/N\to0$. (f) The
  four fixed-$N$ Exp1 curves and their fixed-$N$ zero-noise estimates at $G=0$ from
  panels (a)--(d). (g) Ordinary unweighted quadratic fits of those four
  estimates as functions
  of $x=1/N$. The solid curve uses $N=1$--$4$, while the dashed curve uses
  $N=2$--$4$ to diagnose sensitivity to including the coarsest $N=1$ circuit.
  The horizontal dashed line is the independently computed expectation value
  under exact time evolution.
  (h) Absolute deviations from the expectation value under exact time
  evolution for the two extrapolated estimates and the noiseless circuit
  values at $N=10$ and $N=15$.
  }
  \label{fig:app_two_stage_minus_one}
\end{figure*}

Figure~\ref{fig:app_two_stage_minus_one} summarizes an additional sequential
two-stage extrapolation analysis for $\theta_h=\theta_J=-1$. Panels (a)--(f)
show the fixed-$N$ TENL-assisted ZNE data and fixed-$N$ zero-noise estimates, while
panel (g) is discussed in Appendix~\ref{app:trotter_details}.

\subsection{\texorpdfstring{Dataset-wise evaluation of TENL-assisted ZNE}{Dataset-wise evaluation of TENL-assisted ZNE}}
\label{app:hardware_dataset_overview}

\begin{figure*}[t]
  \centering
  \includegraphics[width=0.98\textwidth]{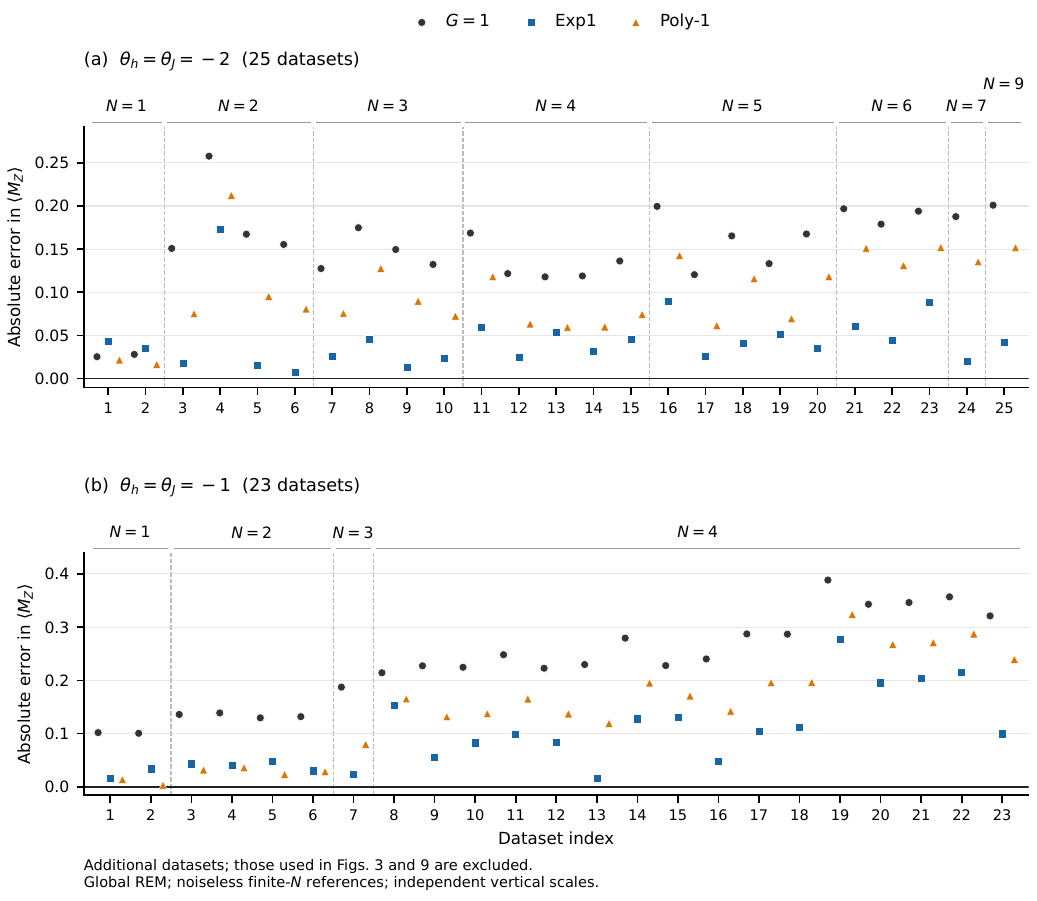}
  \caption{
  \justifying
  Additional dataset-wise comparison of TENL-assisted ZNE.
  (a) Twenty-five hardware datasets with $\theta_h=\theta_J=-2$.
  (b) Twenty-three hardware datasets with $\theta_h=\theta_J=-1$.
  All datasets used in Figs.~\ref{fig:hardware_two_stage_extrapolation}
  and~\ref{fig:app_two_stage_minus_one} are excluded.
  Circles show the estimates at $G=1$, squares the Exp1 zero-noise estimates,
  and triangles the Poly-1 zero-noise estimates. All estimates use global
  observable-level REM. The plotted absolute errors are relative to the
  independently computed noiseless values of the corresponding $N$-step
  circuits.
  Datasets are indexed separately within each panel, and the block labels give
  the Trotter step number $N$. All repeat-level curves within each included
  dataset are retained. The two panels use independent vertical scales.
  }
  \label{fig:app_hardware_zne_dataset_overview}
\end{figure*}

Figure~\ref{fig:app_hardware_zne_dataset_overview} reports additional fixed-$N$
results for $25$ hardware datasets with $\theta_h=\theta_J=-2$ and $23$
with $\theta_h=\theta_J=-1$. All eight datasets used in
Figs.~\ref{fig:hardware_two_stage_extrapolation}
and~\ref{fig:app_two_stage_minus_one} are excluded from this $48$-record summary.
Datasets are indexed separately within each panel. All $12$
complete repeat-level curves within each included dataset are retained.

For this dataset-wise analysis, all expectation values are processed with
global observable-level REM using the full $2^9\times2^9$ readout-response
matrix. At each fixed $N$, Exp1 and Poly-1 are fitted by unweighted least
squares to the repeat-mean expectation values at all seven gains
$G\in\{1,1.2,1.4,1.6,1.8,2,3\}$. Each estimate is compared with the
independently computed noiseless value of the corresponding $N$-step
circuit. Thus, the plotted absolute errors
measure the first-stage ZNE accuracy at fixed $N$, before Trotter-error
extrapolation. The associated Exp1 and Poly-1 uncertainty analysis uses
$2000$ paired bootstrap resamples of complete seven-gain curves;
Fig.~\ref{fig:app_hardware_zne_dataset_overview} displays point-estimate
errors only.

\section{Characterization of the Superconducting Quantum Processor}
\label{app:hardware_parameters}

The hardware experiments were performed primarily in March using the physical
qubits $q_1,q_2,q_3,q_4,q_9,q_{10},q_{11},q_{12}$, and $q_{13}$ of the
13-qubit superconducting quantum processor.
The processor was recalibrated more frequently than monthly throughout the
experimental campaign. However, a complete device benchmark was not performed
after every calibration.
Tables~\ref{tab:app_device_single_qubit_feb}--\ref{tab:app_device_cz}
therefore report three representative device-characterization snapshots
recorded in February, April, and July. The qubit frequencies are
reported in gigahertz, the coherence times in microseconds, the gate durations
in nanoseconds, and the error rates in percent. We denote by
$\epsilon_{0\rightarrow1}$ the probability
of reporting $1$ after preparing $0$, by $\epsilon_{1\rightarrow0}$ the
probability of reporting $0$ after preparing $1$, and by
$\epsilon_{\rm 1q}$ the reported single-qubit gate error rate. The reported
single-qubit gate duration was $40\,\mathrm{ns}$ for every selected qubit in
all three snapshots.

\begin{table}[htbp]
  \centering
  \begingroup
  \small
  \setlength{\tabcolsep}{5.5pt}
  \caption{
  Single-qubit device-characterization data recorded in February for the nine
  physical qubits used in the hardware experiments. The error-rate columns are
  reported in percent.
  }
  \label{tab:app_device_single_qubit_feb}
  \begin{tabular}{lrrrrrr}
    \toprule
    Qubit & $f_q$ (GHz) & $T_1$ ($\mu\mathrm{s}$) & $T_2$ ($\mu\mathrm{s}$)
    & $\epsilon_{0\rightarrow1}$ (\%) & $\epsilon_{1\rightarrow0}$ (\%)
    & $\epsilon_{\rm 1q}$ (\%) \\
    \midrule
    $q_1$  & 5.119 & 86.4  & 68.9 & 0.60 & 2.09 & 0.0564 \\
    $q_2$  & 4.923 & 80.7  & 17.2 & 0.46 & 0.95 & 0.1320 \\
    $q_3$  & 5.092 & 65.0  & 60.7 & 0.47 & 1.79 & 0.0619 \\
    $q_4$  & 5.152 & 75.8  & 66.2 & 0.65 & 1.21 & 0.0933 \\
    $q_9$  & 5.084 & 101.7 & 72.9 & 0.10 & 0.42 & 0.0464 \\
    $q_{10}$ & 5.043 & 102.6 & 27.3 & 0.04 & 0.33 & 0.0431 \\
    $q_{11}$ & 5.115 & 96.3  & 37.4 & 0.27 & 2.25 & 0.0839 \\
    $q_{12}$ & 5.095 & 91.4  & 91.8 & 0.16 & 0.86 & 0.0342 \\
    $q_{13}$ & 4.817 & 94.5  & 19.5 & 0.15 & 0.88 & 0.0571 \\
    \bottomrule
  \end{tabular}
  \endgroup
\end{table}

\begin{table}[htbp]
  \centering
  \begingroup
  \small
  \setlength{\tabcolsep}{5.5pt}
  \caption{
  Single-qubit device-characterization data recorded in April for the nine
  physical qubits used in the hardware experiments. The error-rate columns are
  reported in percent.
  }
  \label{tab:app_device_single_qubit_apr}
  \begin{tabular}{lrrrrrr}
    \toprule
    Qubit & $f_q$ (GHz) & $T_1$ ($\mu\mathrm{s}$) & $T_2$ ($\mu\mathrm{s}$)
    & $\epsilon_{0\rightarrow1}$ (\%) & $\epsilon_{1\rightarrow0}$ (\%)
    & $\epsilon_{\rm 1q}$ (\%) \\
    \midrule
    $q_1$  & 5.121 & 86.4  & 68.9 & 0.65 & 1.26  & 0.2037 \\
    $q_2$  & 4.916 & 80.7  & 17.2 & 0.97 & 1.55  & 0.0667 \\
    $q_3$  & 5.091 & 65.0  & 60.7 & 1.19 & 10.91 & 0.0520 \\
    $q_4$  & 5.154 & 75.8  & 66.2 & 1.14 & 3.52  & 0.0522 \\
    $q_9$  & 5.086 & 101.7 & 72.9 & 0.27 & 2.21  & 0.0584 \\
    $q_{10}$ & 5.051 & 102.6 & 27.3 & 0.07 & 2.26 & 0.0540 \\
    $q_{11}$ & 5.119 & 96.3  & 37.4 & 0.18 & 0.70 & 0.0418 \\
    $q_{12}$ & 5.096 & 91.4  & 91.8 & 0.24 & 1.32 & 0.1155 \\
    $q_{13}$ & 4.826 & 94.5  & 19.5 & 0.12 & 1.24 & 0.0543 \\
    \bottomrule
  \end{tabular}
  \endgroup
\end{table}

\begin{table}[htbp]
  \centering
  \begingroup
  \small
  \setlength{\tabcolsep}{5.5pt}
  \caption{
  Single-qubit device-characterization data recorded in July for the nine
  physical qubits used in the hardware experiments. The error-rate columns are
  reported in percent.
  }
  \label{tab:app_device_single_qubit_jul}
  \begin{tabular}{lrrrrrr}
    \toprule
    Qubit & $f_q$ (GHz) & $T_1$ ($\mu\mathrm{s}$) & $T_2$ ($\mu\mathrm{s}$)
    & $\epsilon_{0\rightarrow1}$ (\%) & $\epsilon_{1\rightarrow0}$ (\%)
    & $\epsilon_{\rm 1q}$ (\%) \\
    \midrule
    $q_1$  & 5.056 & 57.8  & 68.9 & 0.54 & 1.47 & 0.0407 \\
    $q_2$  & 4.919 & 80.7  & 17.2 & 0.71 & 2.26 & 0.0692 \\
    $q_3$  & 5.091 & 65.0  & 60.7 & 0.86 & 9.79 & 0.0303 \\
    $q_4$  & 5.153 & 75.8  & 66.2 & 0.96 & 3.69 & 0.1946 \\
    $q_9$  & 5.085 & 101.7 & 72.9 & 0.31 & 4.04 & 0.0589 \\
    $q_{10}$ & 5.048 & 102.6 & 27.3 & 0.11 & 2.46 & 0.0579 \\
    $q_{11}$ & 5.117 & 96.3  & 37.4 & 0.24 & 0.87 & 0.0378 \\
    $q_{12}$ & 5.096 & 91.4  & 91.8 & 0.69 & 2.10 & 0.0268 \\
    $q_{13}$ & 4.822 & 94.5  & 19.5 & 0.10 & 0.90 & 0.0621 \\
    \bottomrule
  \end{tabular}
  \endgroup
\end{table}

\begin{table}[htbp]
  \centering
  \begingroup
  \small
  \setlength{\tabcolsep}{7pt}
  \caption{
  Two-qubit device-characterization data for the ten hardware couplers whose
  endpoints both belong to the selected nine-qubit subgraph. The reported CZ
  gate error rates are given in percent. The gate duration for each coupler
  was unchanged across the three snapshots.
  }
  \label{tab:app_device_cz}
  \begin{tabular}{lrrrr}
    \toprule
    Coupler & February (\%) & April (\%) & July (\%)
    & CZ duration (ns) \\
    \midrule
    $q_1$--$q_2$     & 1.0310 & 1.1291 & 0.9162 & 83 \\
    $q_1$--$q_{13}$  & 0.6206 & 2.1145 & 0.4853 & 87 \\
    $q_2$--$q_3$     & 1.0331 & 1.2935 & 0.8936 & 94 \\
    $q_2$--$q_4$     & 1.0974 & 1.0350 & 0.7284 & 95 \\
    $q_4$--$q_9$     & 0.8960 & 0.5739 & 0.8475 & 87 \\
    $q_4$--$q_{13}$  & 0.4206 & 0.3670 & 0.6820 & 87 \\
    $q_9$--$q_{10}$  & 0.4261 & 0.4998 & 0.4659 & 87 \\
    $q_9$--$q_{11}$  & 0.7711 & 0.9914 & 0.8659 & 91 \\
    $q_{11}$--$q_{13}$ & 0.5838 & 1.0806 & 0.9367 & 85 \\
    $q_{12}$--$q_{13}$ & 0.5416 & 0.0269 & 0.0448 & 86 \\
    \bottomrule
  \end{tabular}
  \endgroup
\end{table}

The variation among the three snapshots is retained
because the tabulated data describe distinct device states. These values
characterize representative hardware conditions over the period covered by
the available benchmark records; the TENL regression itself is learned from
the measured structure-matched Clifford expectation values rather than from
the tabulated device error rates in
Tables~\ref{tab:app_device_single_qubit_feb}--\ref{tab:app_device_cz}.

\section{Additional Diagnostics for Sequential Two-Stage Extrapolation}
\label{app:trotter_details}

This appendix records additional diagnostics for the second stage of the
sequential two-stage extrapolation. TENL-assisted ZNE first obtains a
fixed-$N$ zero-noise estimate independently at each Trotter step
number $N$ using the Exp1 noise-gain ansatz. Only those fixed-$N$
zero-noise estimates enter the subsequent fit in
$x=1/N$.

Because the circuits use the second-order symmetric Trotter formula in
Eq.~\eqref{eq:ising_trotter_step}, the leading algorithmic error scales as
$\mathcal{O}(N^{-2})$ at fixed total evolution time. Moreover, the symmetric
composition cancels odd powers in the step size
\cite{suzukiGeneralTheoryFractal1991,hatanoFindingExponentialProduct2005,childsTheoryTrotterError2021}.
The resulting intercept fit follows the broader Trotter-error-mitigation
strategy of using finite-step simulations to infer zero-step-size observables
\cite{endoMitigatingAlgorithmicErrors2019,rendonImprovedAccuracyTrotter2024,watsonExponentiallyReducedCircuit2025,mohammadipourDirectAnalysisZNE2025}.
We therefore fit the
hardware-noise-mitigated expectation values as functions of
\begin{equation}
  x=\frac{1}{N}
  \label{eq:app_trotter_x}
\end{equation}
using even-polynomial ans\"atze,
\begin{equation}
  F_{2p}(x)
  =
  a_0+a_2x^2+a_4x^4+\cdots+a_{2p}x^{2p}.
  \label{eq:app_trotter_even_fit}
\end{equation}
The zero-Trotter-error estimate is the fitted intercept $a_0=F_{2p}(0)$. For
the $\theta_h=\theta_J=-2$ analysis in
Fig.~\ref{fig:hardware_two_stage_extrapolation}, we compare the second-,
fourth-, and sixth-order fitting bases, namely
\begin{equation}
  a_0+a_2x^2,\qquad
  a_0+a_2x^2+a_4x^4,\qquad
  a_0+a_2x^2+a_4x^4+a_6x^6 .
  \label{eq:app_trotter_fit_bases}
\end{equation}
For the $\theta_h=\theta_J=-1$ data in
Fig.~\ref{fig:app_two_stage_minus_one}(g), we instead use the quadratic form
and compare the $N=1$--$4$ and $N=2$--$4$ fitting windows. This comparison
diagnoses sensitivity to including the coarsest $N=1$ circuit; the same
independently computed expectation value under exact time evolution
is used only as a benchmark. Together, panels (a)--(h) document the fixed-$N$
hardware-noise extrapolations and the subsequent fit-window sensitivity of the
second-stage Trotter-error extrapolation in the same parameter regime.

\section{Sparse Pauli Dynamics Simulation Details}
\label{app:spd_details}

\begin{figure*}[htbp!]
 \centering
 \begin{subfigure}{0.24\textwidth}
        \centering
        \includegraphics[width=\linewidth]{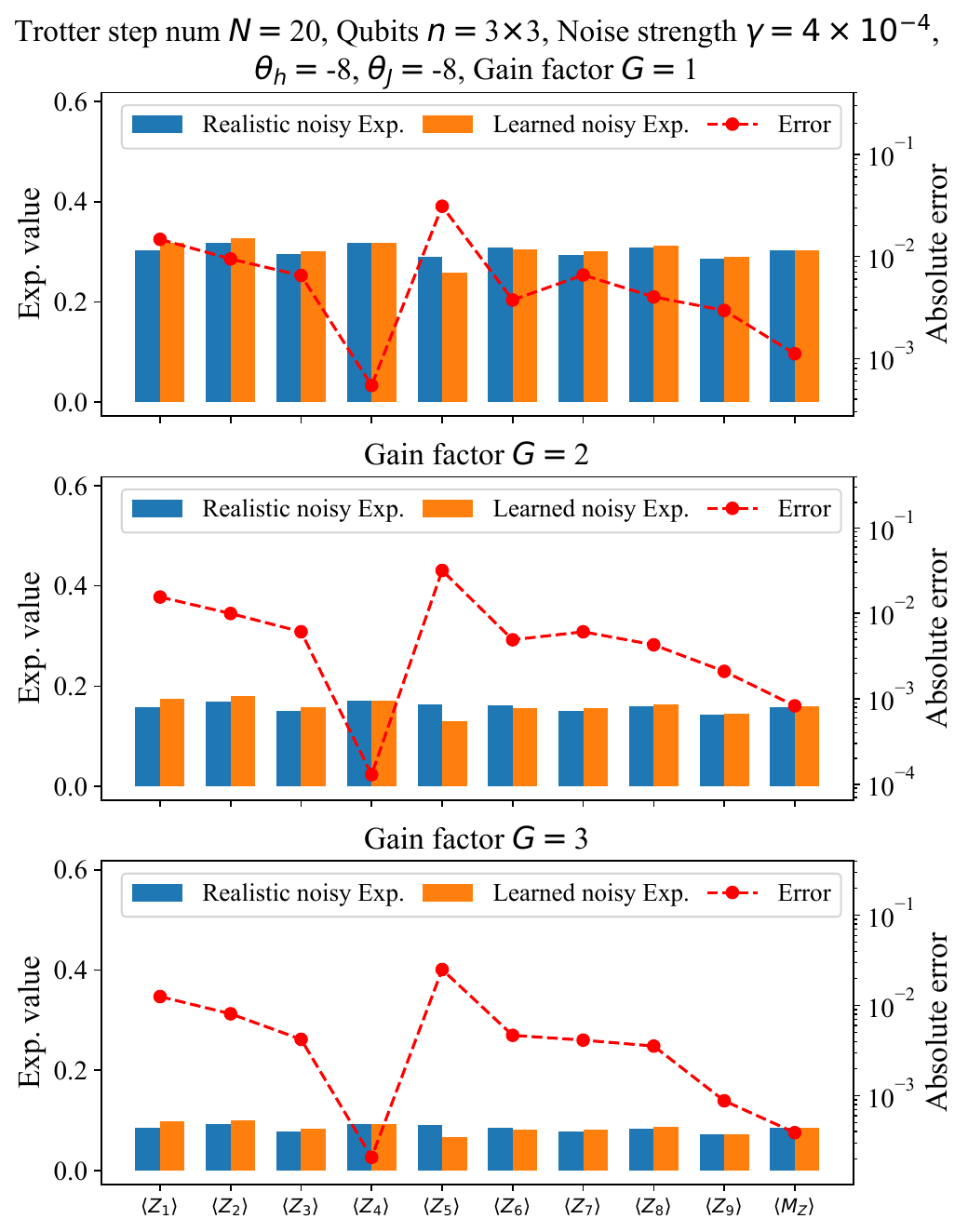}
        \caption{}
        \label{fig:app_large_scale_validation_a}
    \end{subfigure}
  \begin{subfigure}{0.24\textwidth}
        \centering
        \includegraphics[width=\linewidth]{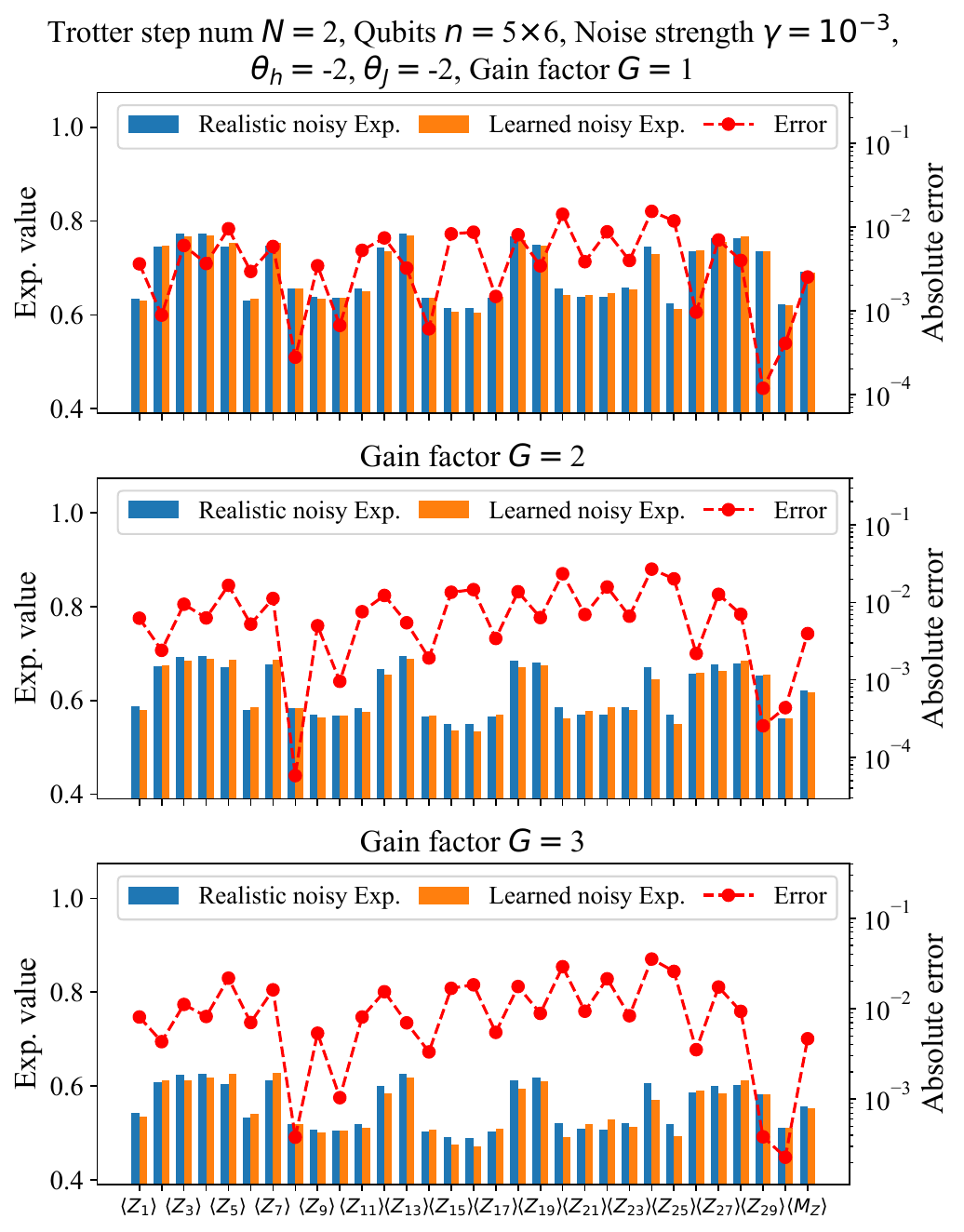}
        \caption{}
        \label{fig:app_large_scale_validation_b}
    \end{subfigure}
\begin{subfigure}{0.24\textwidth}
        \centering
        \includegraphics[width=\linewidth]{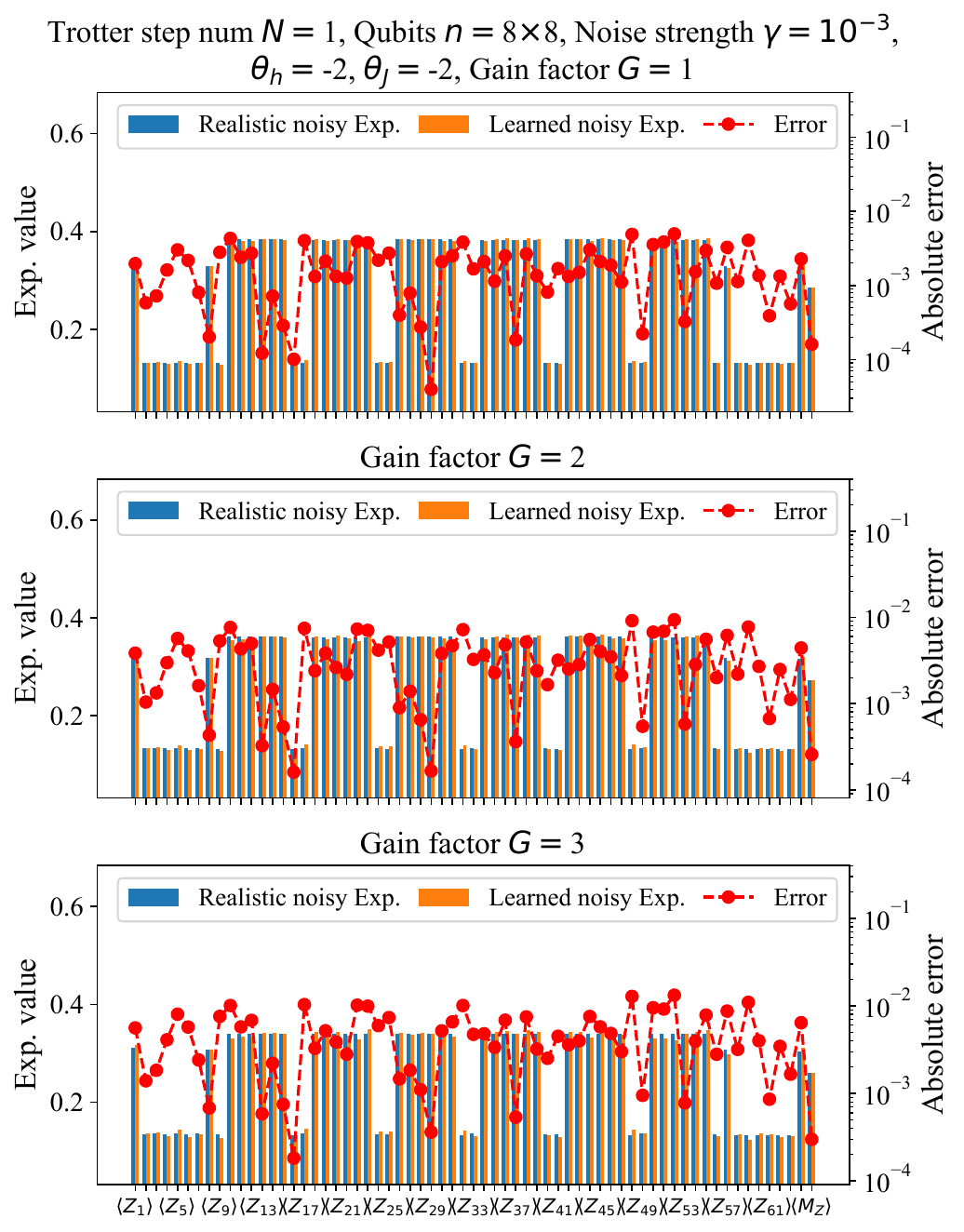}
        \caption{}
        \label{fig:app_large_scale_validation_c}
    \end{subfigure}
    \begin{subfigure}{0.24\textwidth}
        \centering
        \includegraphics[width=\linewidth]{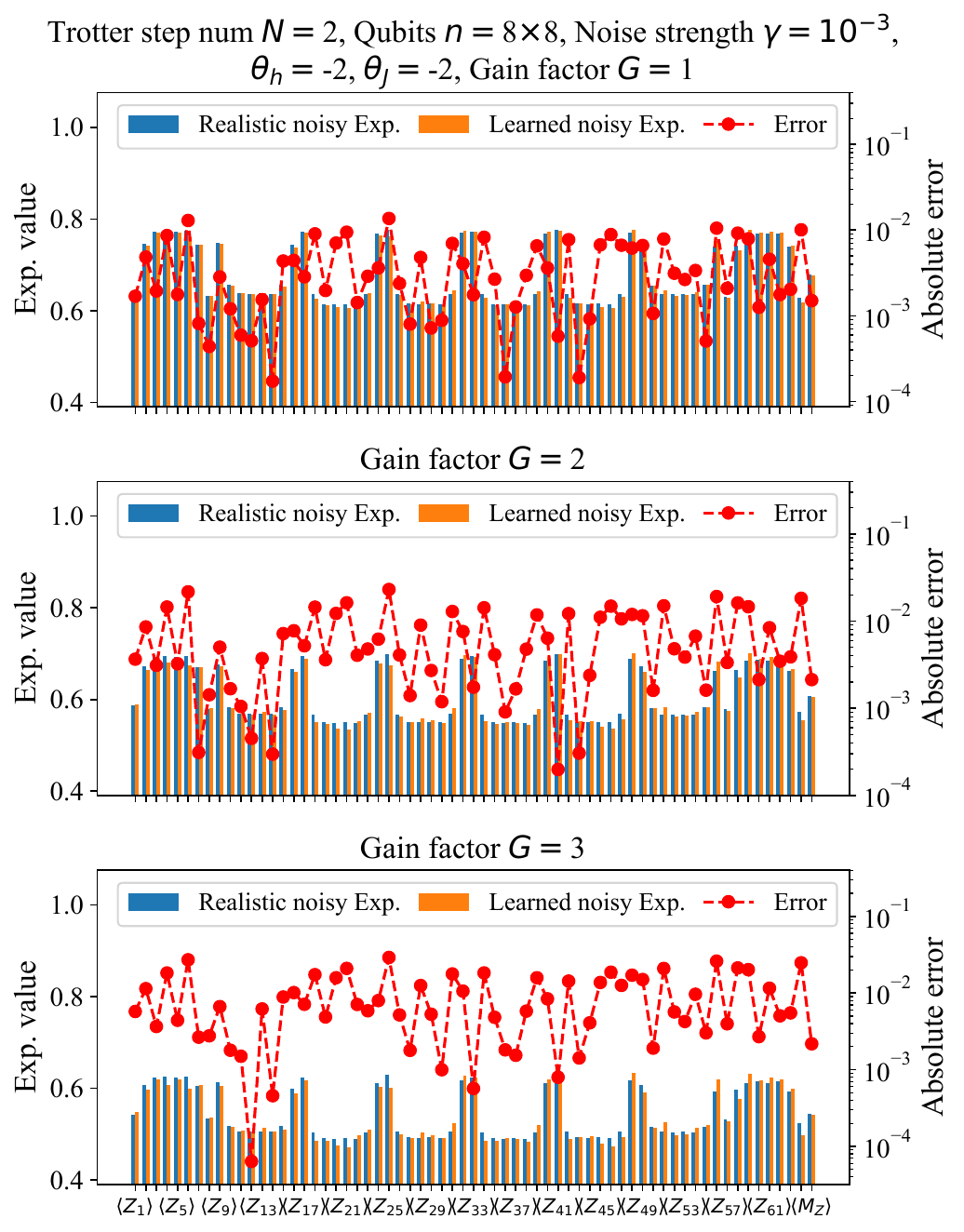}
        \caption{}
        \label{fig:app_large_scale_validation_d}
    \end{subfigure}
\caption{
\justifying
Additional numerical evaluation of the learned TENL model. Blue bars show
noisy expectation values generated by the synthetic sparse
Pauli--Lindblad noise model, orange bars show the corresponding TENL-model
predictions, and red dashed
curves show the absolute errors. Results are reported for $G=1,2,3$. (a)
$3\times3$ lattice with $N=20$, $\theta_h=\theta_J=-8$, and
$\gamma=4\times10^{-4}$. (b) $5\times6$ lattice with $N=2$,
$\theta_h=\theta_J=-2$, and $\gamma=10^{-3}$. (c) $8\times8$ lattice with
$N=1$, $\theta_h=\theta_J=-2$, and $\gamma=10^{-3}$. (d) $8\times8$ lattice
with $N=2$, $\theta_h=\theta_J=-2$, and $\gamma=10^{-3}$.
}
\label{fig:app_large_scale_validation}
\end{figure*}

Here we summarize the SPD method used in the large-scale numerical simulations.
Our implementation follows Refs.~\cite{doi:10.1126/sciadv.adk4321,rudolphPauliPropagationComputational2025}, with a
maximum-path-number truncation used to control the classical cost.
The numerical second-order symmetric Trotter sequence, parallel interaction
layers, and rectangular
connectivity are shown in Fig.~\ref{fig:large_scale_validation}(a)--(c).
Figure~\ref{fig:app_large_scale_validation} supplements the observable-resolved
main-text example with additional circuit sizes and Trotter step numbers.

\paragraph{Heisenberg-picture representation.}
SPD estimates expectation values by propagating observables backward through the
circuit. For an observable written as a linear combination of Pauli operators,
\begin{equation}
  O=\sum_{Q\in\mathcal{S}_O} a_Q Q ,
  \label{eq:appfull_spd_observable}
\end{equation}
each term $a_QQ$ is called a Pauli path. For a circuit $U$, the expectation
value is
\begin{equation}
  \langle O\rangle=\bra{0}U^\dagger O U\ket{0}.
  \label{eq:appfull_spd_expectation}
\end{equation}
SPD evaluates this quantity by updating the Pauli-path expansion of
$U^\dagger O U$.

\paragraph{Pauli rotations.}
Consider a gate of the form
\begin{equation}
  U(\theta)=e^{-i\theta P/2}C ,
  \label{eq:appfull_spd_gate}
\end{equation}
where $P$ is a Pauli operator and $C$ is a Clifford gate. The Clifford part maps
Pauli operators to Pauli operators. The non-Clifford rotation can expand the
Pauli-path set: if a Pauli path $Q$ anticommutes with $P$, the updated
observable contains both $Q$ and $PQ$ components, with coefficients determined
by $\cos\theta$ and $\sin\theta$. The implementation stores canonical Pauli
strings together with complex phases; for anticommuting Hermitian Paulis, the
$\pm i$ phase in $PQ$ is absorbed into the corresponding coefficient.
Equivalently, with this phased-Pauli convention, the coefficient update is
\begin{equation}
  a_Q' =
  \begin{cases}
  a_Q\cos\theta+i a_{PQ}\sin\theta, & \{P,Q\}=0,\\
  a_Q, & [P,Q]=0 .
  \end{cases}
  \label{eq:appfull_spd_coeff_update}
\end{equation}
Thus Pauli rotations are the only gates in our circuit family that can increase
the number of Pauli paths.

\paragraph{Pauli noise channels.}
The elementary Pauli noise channel can be written as
\begin{equation}
  \mathcal{E}(\rho)=w\rho+(1-w)P_{\mathrm{noise}}\rho P_{\mathrm{noise}},
  \label{eq:appfull_spd_pauli_noise}
\end{equation}
where $P_{\mathrm{noise}}$ is a Pauli operator. Since this channel is
self-adjoint, its Heisenberg-picture action on a Pauli operator $Q$ is
\begin{equation}
  \mathcal{E}^\dagger(Q)=
  \begin{cases}
  Q, & [P_{\mathrm{noise}},Q]=0,\\
  (2w-1)Q, & \{P_{\mathrm{noise}},Q\}=0 .
  \end{cases}
  \label{eq:appfull_spd_noise_update}
\end{equation}
Pauli noise therefore does not create new Pauli paths; it only rescales the
coefficients of existing paths.

\paragraph{Truncation.}
Repeated non-Clifford rotations can cause the number of Pauli paths to grow
exponentially. To obtain a controlled approximation, we truncate the expansion
after each Pauli rotation. In our implementation, whenever the number of Pauli
paths exceeds $M_{\max}$, we retain the $M_{\max}$ paths with the largest
coefficient magnitudes and discard the rest. The parameter $M_{\max}$ therefore
sets the classical simulation cost.

For the main-text target-reconstruction results in
Fig.~\ref{fig:large_scale_validation}, we use $M_{\max}=10^7$. Let
$\mathcal{D}_r$ denote the set of Pauli paths discarded at truncation step $r$,
with coefficients $a_Q^{(r)}$ immediately before truncation. Because the
remaining Heisenberg-picture propagation consists of unitary conjugations and
unital Pauli-noise maps, the triangle inequality gives the rigorous bound
\begin{equation}
  \epsilon_{\rm trunc}
  \leq
  \sum_r\sum_{Q\in\mathcal{D}_r}\left|a_Q^{(r)}\right| .
  \label{eq:app_spd_discarded_coefficient_bound}
\end{equation}
We evaluate this bound separately for every reported local expectation value
$\langle Z_i\rangle$ and for $\langle M_Z\rangle$. The maximum of these bounds
over the main-text target-reconstruction data is below $10^{-4}$.

\paragraph{Finite-shot sampling.}
SPD is also used to emulate finite-shot expectation values in the TENL training
stage. For a Pauli observable $Q$ with exact expectation value $\langle Q\rangle$,
we sample measurement outcomes from a Bernoulli distribution with
\begin{equation}
  p=\frac{\langle Q\rangle+1}{2}.
  \label{eq:appfull_spd_sampling_prob}
\end{equation}
For $N_{\mathrm{shot}}$ shots, the empirical estimator is
\begin{equation}
  \widehat{\langle Q\rangle}
  =
  \frac{2}{N_{\mathrm{shot}}}
  \mathrm{Binomial}\!\left(N_{\mathrm{shot}},p\right)-1 .
  \label{eq:appfull_spd_finite_shot_estimator}
\end{equation}
It is unbiased and has variance
\begin{equation}
  \mathrm{Var}\!\left[\widehat{\langle Q\rangle}\right]
  =
  \frac{1-\langle Q\rangle^2}{N_{\mathrm{shot}}}.
  \label{eq:appfull_spd_finite_shot_variance}
\end{equation}
For observables containing multiple Pauli terms, we sample each Pauli component
and combine the corresponding empirical estimates according to the observable
coefficients.

\clearpage
\section{Sensitivity to Clifford Training-Circuit and Shot Budgets}
\label{app:lcqem_resource_sensitivity}

We supplement the fixed-budget target-reconstruction calculation in
Fig.~\ref{fig:large_scale_validation} with two one-factor resource scans.  The
purpose is to quantify how the TENL-model prediction error changes when the
number of Clifford training circuits or the finite-shot budget is varied.  The
study covers 14 rectangular Ising-circuit configurations, including systems of
up to 64 qubits and Trotter depths from $N=1$ to $N=20$.  All configurations
except the deepest $3\times3$, $N=20$ instance use
$\theta_h=\theta_J=-2$; the latter uses $\theta_h=\theta_J=-8$.

To keep the scan tractable, learning and evaluation are restricted to
\begin{equation}
  \mathcal{S}_Z=\{Z_0,Z_2,Z_4,Z_6,Z_8\}.
  \label{eq:app_resource_selected_observables}
\end{equation}
For a noise-gain factor $G$, the reported selected-observable mean absolute
error is
\begin{equation}
  \mathrm{MAE}_G
  =\frac{1}{|\mathcal{S}_Z|}
  \sum_{Z_i\in\mathcal{S}_Z}
  \left|
    \langle Z_i\rangle_{\mathrm{syn},G}
    -\langle Z_i\rangle_{\mathrm{TENL},G}
  \right|,
  \qquad
  \overline{\mathrm{MAE}}=\frac{\mathrm{MAE}_1+\mathrm{MAE}_2}{2}.
  \label{eq:app_resource_mae}
\end{equation}
Here the target values from the synthetic SPL noise model and the learned TENL
model are evaluated deterministically after the finite-shot learning stage.
We restrict learning
to these observables, retain at most $M_{\max}=10^5$ Pauli paths, and report
$G=1,2$.

In the Clifford-count scan, the number of base Clifford circuits per observable
is varied over $C\in\{5,10,20,30,40,60\}$ while fixing the training budget at
256 shots per Clifford--observable pair.  Each value of $C$ is repeated five
times.  Within a repeat, the circuit sets are nested prefixes of one seeded
permutation; across repeats, independently selected subsets provide the
variation for $C<60$.  In the shot-count scan, the budget is varied over
$S\in\{64,128,256,512,1024,2048,4096,8192\}$ while using one fixed subset of
$C=30$ Clifford circuits.  Each value of $S$ is repeated ten times.  Separate
warm-up runs are excluded from every reported statistic.  Curves show the
repeat mean, and error bars denote one sample standard deviation.

\begin{figure*}[t!]
  \centering
  \includegraphics[width=0.98\textwidth]{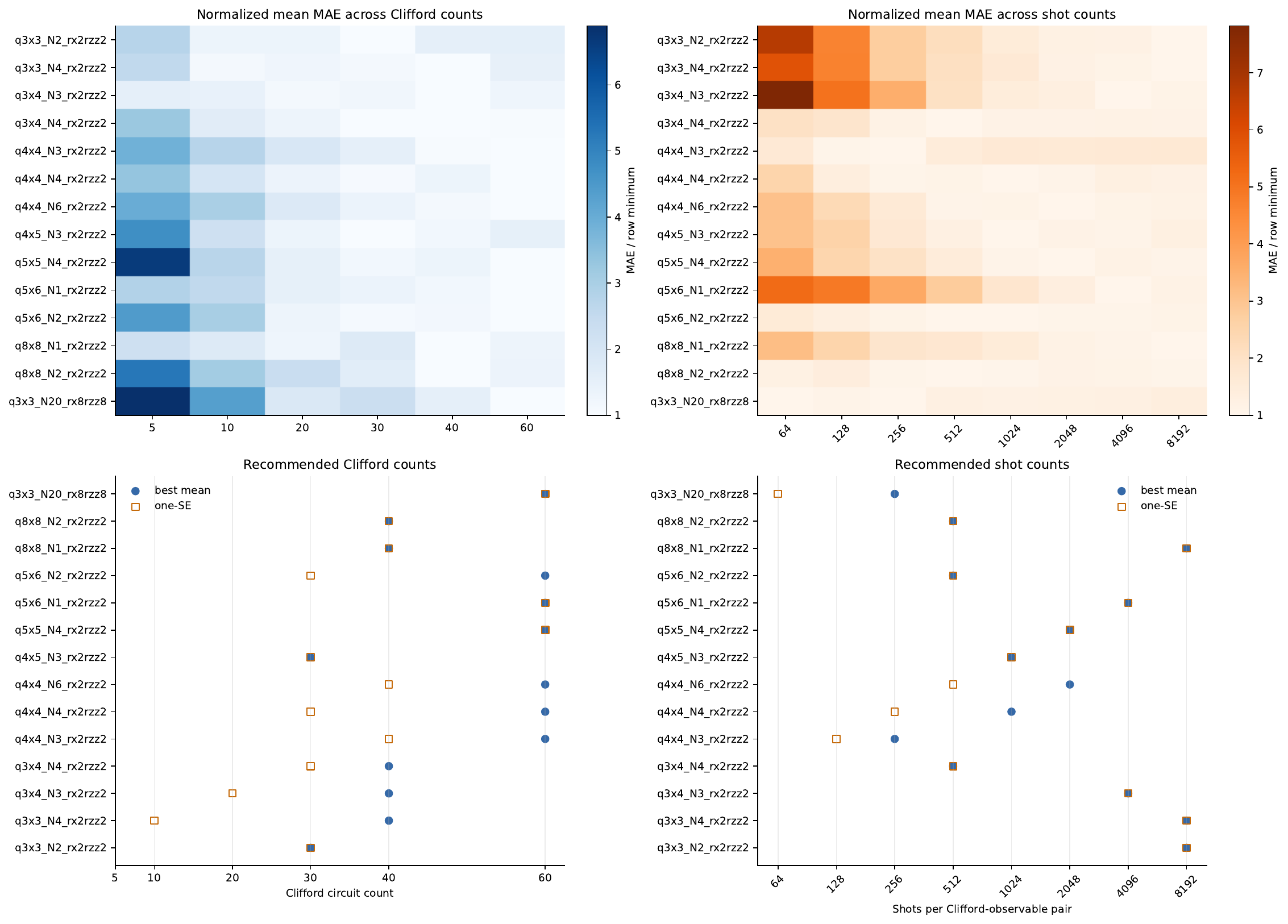}
  \caption{
  \justifying
  Cross-configuration summary of the Clifford-count and shot-count scans.
  (a,b) The mean two-gain error $\overline{\mathrm{MAE}}$ at each resource value,
  divided by the minimum value in the corresponding configuration row.  Thus,
  the color scale describes relative sensitivity within a configuration and
  does not compare absolute errors between rows.  (c,d) Resource values that
  minimize the repeat-mean $\overline{\mathrm{MAE}}$ (filled circles), together
  with an exploratory one-standard-error candidate (open squares).  The latter
  is the smallest scanned resource value whose repeat-mean
  $\overline{\mathrm{MAE}}$ does not exceed the best mean plus the standard
  error of that best point.  Configuration labels encode the lattice size,
  Trotter depth $N$, and rotation-angle setting.
  }
  \label{fig:app_resource_sensitivity_overview}
\end{figure*}

The summary in Fig.~\ref{fig:app_resource_sensitivity_overview} shows that the
best sampled budget is configuration dependent.  For the Clifford-count scan,
the best repeat-mean $\overline{\mathrm{MAE}}$ occurs at $C=30$, 40, and 60 for
2, 5, and 7 of the 14 configurations, respectively.  The one-standard-error
screening rule selects a smaller value than the best-mean choice in 7
configurations, indicating that the mean-error minimum is not always resolved
relative to repeat variability.  For the shot-count scan, the best-mean choices
range from 256 to 8192 shots: 2, 3, 2, 2, 2, and 3 configurations select 256,
512, 1024, 2048, 4096, and 8192 shots, respectively.  The corresponding
one-standard-error choice is smaller in 4 configurations.

\begin{figure*}[t!]
  \centering
  \includegraphics[width=0.98\textwidth]{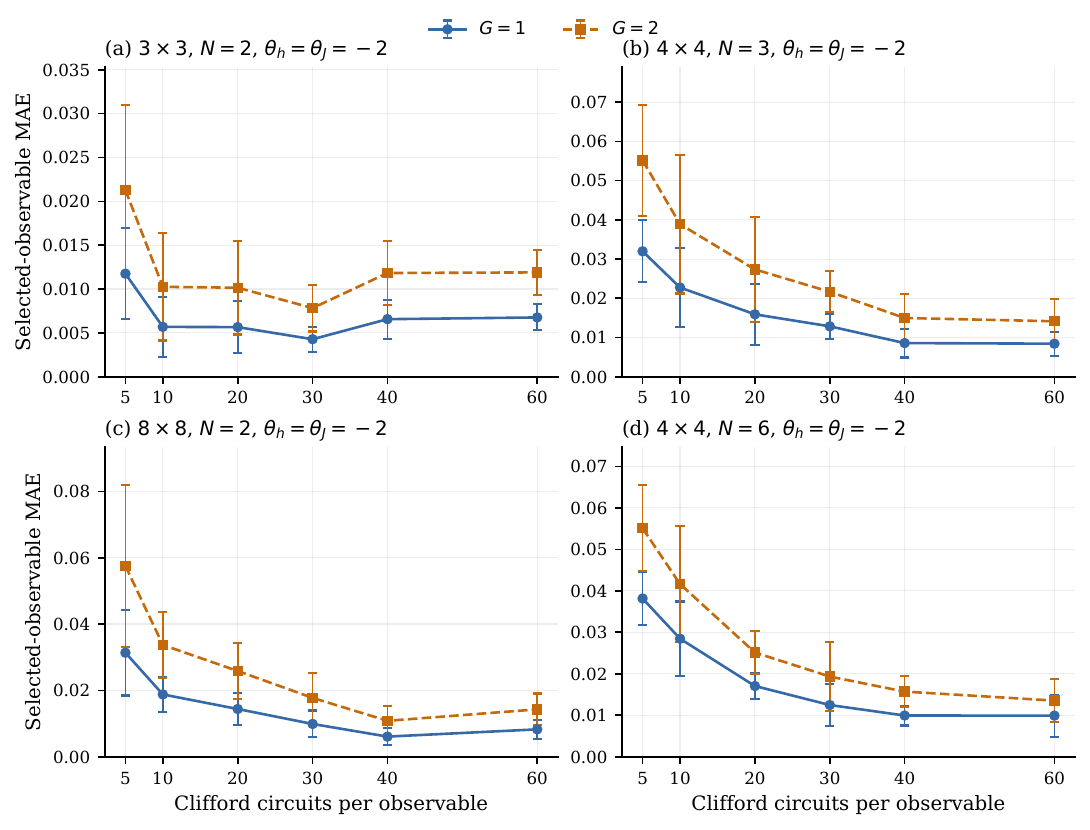}
  \caption{
  \justifying
  Representative selected-observable errors versus the number of base
  Clifford training circuits per observable.  The four panels cover a shallow
  small system, an intermediate system, a shallow 64-qubit system, and a
  deeper intermediate-size system.  Blue circles and orange squares denote
  $G=1$ and $G=2$,
  respectively.  Points are means over five repeats and error bars are one
  sample standard deviation; the finite-shot budget is fixed at 256 shots per
  Clifford--observable pair.  Each panel starts at zero but uses its own
  vertical range to resolve within-configuration changes.
  }
  \label{fig:app_clifford_count_curves}
\end{figure*}

Figure~\ref{fig:app_clifford_count_curves} illustrates the heterogeneous
dependence hidden by a single aggregate recommendation.  The selected-error
curves generally improve strongly between $C=5$ and the intermediate or largest
training sets, but they need not be monotone for finite circuit subsets and
finite-shot training data.  In particular, the $3\times3$, $N=2$ example has
its lowest mean near $C=30$, whereas the $8\times8$, $N=2$ case improves to
$C=40$ before changing only modestly at $C=60$.  The $4\times4$, $N=6$ case
also improves across the sweep, with most of its reduction achieved by
$C=40$ and only a modest additional change at $C=60$.

\begin{figure*}[t!]
  \centering
  \includegraphics[width=0.98\textwidth]{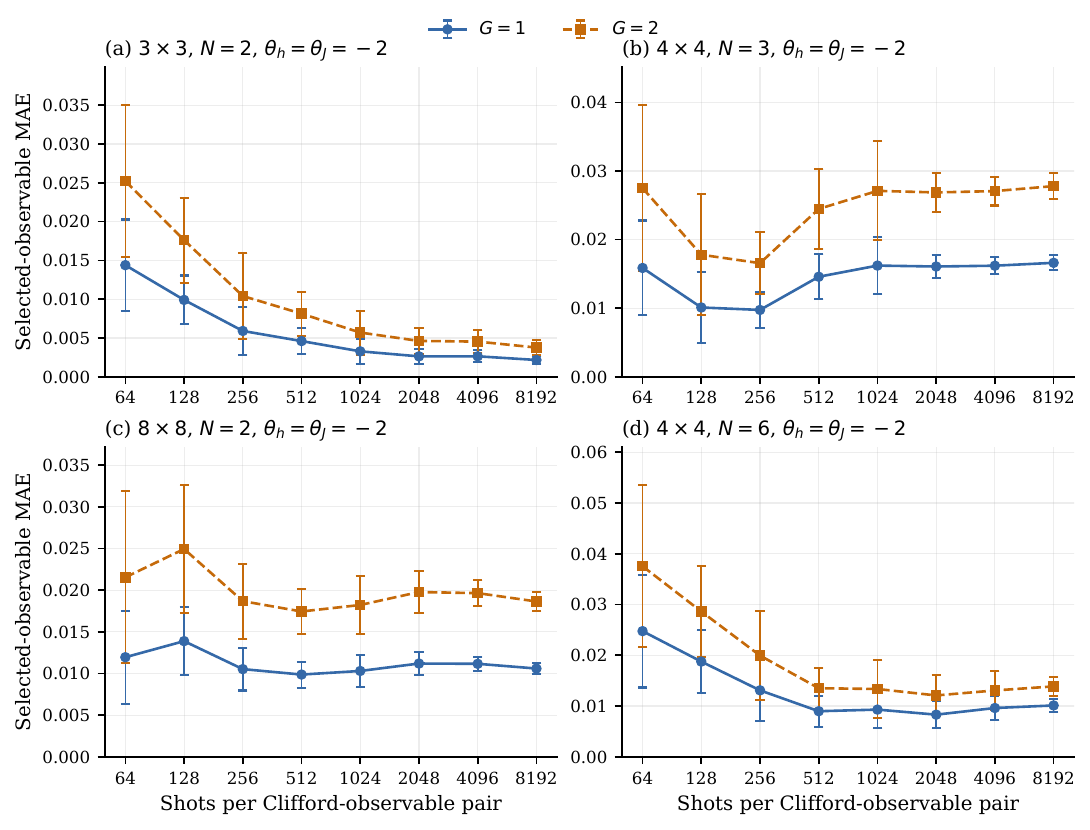}
  \caption{
  \justifying
  Representative selected-observable errors versus the finite-shot budget.
  Configurations, markers, and vertical-axis conventions match
  Fig.~\ref{fig:app_clifford_count_curves}.  Points are means over ten repeats
  and error bars are one sample standard deviation.  The Clifford training set
  is fixed at 30 circuits per observable, and the horizontal axis is logarithmic
  with base two.
  }
  \label{fig:app_shot_count_curves}
\end{figure*}

The shot-count examples in Fig.~\ref{fig:app_shot_count_curves} likewise show
that additional shots do not produce a universal monotone trend in prediction
error.  The $3\times3$, $N=2$ case improves throughout most of the sampled
range.  The $4\times4$, $N=6$ example decreases sharply through 512 shots,
reaches its smallest repeat-mean two-gain error at 2048 shots, and then remains
on a shallow plateau.  The $4\times4$, $N=3$ and $8\times8$, $N=2$ examples
remain nonmonotone, with their smallest repeat means at 256 and 512 shots,
respectively.

The Clifford and
shot budgets are varied separately, and the protocol uses only five selected
local observables, $G=1,2$, and $M_{\max}=10^5$.
For comparison, the protocol in Fig.~\ref{fig:large_scale_validation} uses
$60$ Clifford training circuits and $2048$ shots per noisy training expectation
value to reconstruct $\langle Z_i\rangle$ at every site for $G=1,2,3$, with
$M_{\max}=10^7$.

\end{document}